%% file: article.tex
\pdfoutput=1
\documentclass[10pt,journal]{IEEEtran}

\usepackage[T1]{fontenc}
\usepackage{amsmath,amssymb,amsthm,mathtools}
\usepackage{graphicx}
\usepackage{booktabs}
\usepackage{array}
\usepackage{algorithm}
\usepackage{algpseudocode}
\usepackage{cite}
\usepackage{hyperref}
\hypersetup{hidelinks}

\newcommand{\vect}[1]{\mathbf{#1}}
\newcommand{\uvec}[1]{\widehat{\vect{#1}}}
\newcommand{\herm}{\mathsf{H}}
\newcommand{\trans}{\mathsf{T}}
\newcommand{\Gdyad}{\overline{\vect G}}
\newcommand{\dd}{\mathrm{d}}
\newcommand{\jj}{\mathrm{j}}
\newcommand{\abs}[1]{\left\lvert#1\right\rvert}
\newcommand{\norm}[1]{\left\lVert#1\right\rVert}
\newcommand{\Iden}{\vect I}
\newcommand{\sinc}{\operatorname{sinc}}
\newcommand{\degree}{^\circ}
\newcommand{\gs}{\gamma_{\mathrm s}}
\newcommand{\gl}{\gamma_{\mathrm l}}
\newcommand{\ks}{\uvec k_{\mathrm s}}
\newcommand{\kl}{\uvec k_{\mathrm l}}

\theoremstyle{plain}

\newtheorem{proposition}{Proposition}
\newtheorem{corollary}{Corollary}

\makeatletter
\@ifundefined{IEEEproof}{%
  \newenvironment{IEEEproof}{\begin{proof}}{\end{proof}}}{}

\makeatother

\input{fig2_numbers.tex}
\input{fig3_numbers.tex}

\input{fig4_numbers.tex}

\input{fig6_numbers.tex}

\input{fig7_numbers.tex}

\begin{document}

\title{Polarization-Aware LO Deployment and Beamforming in Rotatable Rydberg Receiver Arrays}

\author{Dongnan Xia, Cunhua Pan, Hong Ren, Qihao Peng, Xianzhe Chen, and Jiangzhou Wang%
\thanks{D. Xia, C. Pan, H. Ren, X. Chen, and J. Wang are with the National Mobile Communications Research Laboratory, Southeast University, Nanjing, China (e-mail: \{dnxia, cpan, hren, chen.xianzhe, j.z.wang\}@seu.edu.cn). \emph{(Corresponding authors: Cunhua Pan and Hong Ren.)}}%
\thanks{Q. Peng is with the School of Computer Science and Electronic Engineering, University of Surrey, Guildford, U.K. (e-mail: q.peng@surrey.ac.uk).}}

\maketitle

\begin{abstract}
Rydberg atom quantum receivers (RAQRs) have emerged as a promising technology for wireless communications due to their high sensitivity and continuous frequency tunability.
However, existing scalar atomic beamforming models omit the polarization projection between the signal and local oscillator (LO), which in the scan plane varies with direction and couples with beamforming.
A jointly rotatable RAQR array is considered, with one of the fixed rear LOs selected to illuminate the cells for each steering direction. The channel is derived from the dyadic Green's function and compared with a scalar benchmark.
We prove that the far-field channel decomposes into the scalar channel and a polarization factor independent of cell rotation.
We derive an analytical polarization floor that, for a given sector, depends only on the rotation range. For any fixed number of rear LOs, we prove a global polarization upper bound achieved by the equipartition layout.
We develop a beam control scheme for joint LO selection and cell rotation, and derive the element spacing and cell length on a finite rail, leading to a design procedure.
Numerical results validate the analysis and show how polarization and cell rotation affect LO deployment, achievable rate and array pattern.
\end{abstract}


\section{Introduction}
\label{sec:introduction}

\IEEEPARstart{C}{onventional} metallic antennas must scale physically with the carrier wavelength, and their reception sensitivity is bounded by the thermal noise floor.
Rydberg atom quantum receivers (RAQRs) have emerged as an alternative front-end technology that detects radio-frequency (RF) fields with high sensitivity across continuously tunable frequency bands~\cite{gong2026raqr,chen2026harnessing,peng2026iot}.
An RAQR excites alkali atoms in a vapor cell with probe and coupling lasers and detects an incident RF field through changes in probe transmission~\cite{simons2019mixer}.
Specifically, electromagnetically induced transparency and Autler--Townes splitting map the incident electric field amplitude onto optical transmission variations without metallic scattering inside the sensing volume.
Adding a nearby RF local oscillator (LO), a reference field radiated into the cell by a separate antenna, down-converts the incident signal inside the atoms to an intermediate frequency, and amplitude and phase are read from probe transmission.
Because different Rydberg transitions can be selected by tuning the coupling laser, a single cell operates across different bands without changing its physical dimensions.
Converting the RF field to an optical beam avoids active RF chains and enables sensitivity down to optical shot noise and quantum projection limits.
Multiple vapor cells can also be arranged into arrays to provide spatial gain~\cite{yuan2024mimo}.
Because the glass vapor cells contain no metallic elements, such arrays experience minimal mutual field perturbation and offer an attractive front end for weak signal reception across broad spectrum ranges.

Recent studies have expanded RAQRs from field metrology to wireless communications, covering atomic mixers, equivalent signal models and signal detection.
The authors of~\cite{simons2019mixer} demonstrated phase measurement with a Rydberg mixer, and this architecture is also used to demodulate digital signals in~\cite{holloway2019phase,simons2019antenna}.
The authors of~\cite{jing2020superhet} demonstrated a
superheterodyne receiver based on microwave-dressed Rydberg atoms
for detecting weak microwave fields. Subsequent studies demonstrated
receivers with continuous coverage over broad frequency
ranges~\cite{liu2022continuous,yao2026wideband}.
In~\cite{gong2026raqr,chen2026harnessing,peng2026shotnoise}, equivalent baseband signal and noise models were formulated for wireless RAQRs by accounting for photon shot noise, quantum projection noise (QPN), thermal electronics noise and blackbody radiation (BBR).
Superheterodyne channel capacity optimization was investigated in~\cite{qu2026capacity}, while signal detection for atomic communication links was examined in~\cite{wu2025ook}.
Multi-band atomic communications and integrated sensing and communications were studied in~\cite{cui2026multiband,zhang2026isac}.
In addition, the authors of~\cite{xia2026coverage} analyzed the network coverage of RAQR arrays using stochastic geometry, and secure uplink MIMO reception was investigated in~\cite{liu2026secure}.
RAQRs have also been explored for simultaneous wireless information and power transfer~\cite{peng2025swipt} and satellite uplinks~\cite{peng2025satellites,peng2026shaping}.
The idea of atomic beamforming in a vapor cell was formulated in~\cite{cui2026theory}, where axial phase integration of the signal and LO creates a sinc directional gain.
This scalar framework considers only the field component along one fixed axis, whereas in the scan plane the polarization projection varies with the arrival angle and couples with beam steering.

Rydberg atoms can sense both the amplitude and polarization of the RF electric
field~\cite{sedlacek2013vector,jiao2017floquet,elgee2024polarimetry,schlossberger2026sublevels}, and polarization-sensitive RAQRs
can be classified into static-bias and bias-free readout regimes.
The first regime applies a static magnetic bias field to resolve Zeeman sublevels along the bias quantization axis~\cite{schlossberger2024zeeman}.
Such magnetic sublevel resolution has also been exploited for direction of arrival estimation and polarization sensing in~\cite{chen2026doa}.
In the second regime, bias-free heterodyne mixers respond to the signal component along the LO polarization~\cite{wang2023polarization,yin2024orthogonal}.
In this case, the heterodyne beat note follows, to first order, the inner product between the incident field and the LO polarization and vanishes under orthogonal polarizations~\cite{elgee2024polarimetry}.
Following the bias-free superheterodyne receivers of~\cite{jing2020superhet,gong2026raqr,chen2026harnessing,cui2026theory}, our paper focuses on this regime, in which the LO polarization sets the readout axis.
Electromagnetic models based on the dyadic Green's function have been introduced to capture spatial correlation and vector polarization in large arrays~\cite{dardari2020surfaces,yuan2024mimo}, yet their interaction with finite cell length in atomic beamforming has not been jointly analyzed.

To exploit spatial degrees of freedom, rotatable antennas were investigated in~\cite{zheng2026rotatable,zhou2025rotatable} and movable antennas in~\cite{wan2026toward}, and the effective sensing position of an RAQR was moved optically within a stationary vapor cell in~\cite{peng2026movable}.
These studies show that adjusting element orientation or position can reshape the effective channel gain and improve coverage across wide angular sectors.
Whereas a conventional dipole's polarization axis rotates with the element, rotating a vapor cell adjusts only the phase-matching integration path while the LO polarization axis remains fixed.
When element spacing exceeds half a wavelength in sparse or large arrays, grating lobes can enter the visible region during scanning and can be mitigated through rotation~\cite{yu2015grating}.
In large metasurface antennas, grating lobes caused by the periodic magnitude response of the elements can be suppressed by a waveguide feed layer~\cite{boyarsky2020grating}.
The studies reviewed above leave open how polarization projection and axial phase matching shape the receive pattern of widely spaced RAQR arrays.
Deployment bounds that account for polarization in RAQR arrays are still lacking.

Because phase matching and polarization alignment in a long vapor cell both depend on the LO direction, a stationary cell cannot satisfy both across a sector.
Although rotating the cell under a single fixed LO can achieve phase matching, the fixed LO polarization axis causes a polarization loss at wide angles.
To maintain coverage in a sector, we study a jointly rotatable RAQR array served by a fixed LO layout, selecting one rear LO per steering direction.
Omitting the polarization projection, as in~\cite{cui2026theory}, makes different LO layouts appear equivalent under scalar selection and hides potential losses.

The main packaging constraint on a finite rail is mechanical clearance, which forces rotating enclosures apart by more than one wavelength.
A longer cell increases single-cell gain and directional selectivity up to its optical depth optimum, but reduces the number of cells that fit along a finite rail.
Without matched cell rotation, spacing above one wavelength suffers visible grating lobes across the sector.
In this paper, we compare the dyadic channel model with its scalar counterpart for the same array geometry to isolate the effects of polarization.
We also validate the tractable analysis in the far field under white noise against the exact dyadic channel integral and the full receiver noise covariance.

The main contributions of this paper can be summarized as follows:

1) We derive the exact and far-field channel models of a rotatable RAQR array from the free-space dyadic Green's function considering polarization. We prove that the far-field channel factorizes into the scalar channel times a polarization factor and establish the mirror rule linking phase and polarization matching. Under white noise in the far field, we also show that the array signal-to-noise ratio (SNR) scales linearly with the number of cells, allowing single-cell optimization.

2) We derive an analytical polarization floor under exact phase matching that, for a given sector, depends only on the rotation range and matches the limit for long cells. Inverting the floor gives the smallest rotation range that meets a required polarization level. For a fixed rear LO layout, we prove a global polarization upper bound at every cell length even under phase mismatch, show that only the equipartition layout attains it once the rotation range is sufficient, and prove that two endfire LOs fail at boresight.

3) We develop a beam control scheme that tolerates phase mismatch, optimizes cell rotation for each candidate LO before port selection, and maximizes the array SNR. From the diagonal pitch required to avoid collisions on a finite rail, we derive an optimal optical depth near unity at a fixed per-cell optical input. We also analyze how matched cell rotation and the active LO suppress visible grating lobes through the element response. These results are combined into a design procedure that sets the rotation range, LO layout, cell length and pitch.

4) Simulation results are provided to verify the analytical bounds and compare representative fixed LO layouts in achievable rate and array pattern. It is shown that scalar modeling overstates the settled rates and incurs polarization nulls under dyadic evaluation, whereas matched cell rotation suppresses visible grating lobes under sparse spacing.

The remainder of this paper is organized as follows. Section~\ref{sec:model} introduces the rotatable RAQR array model and its scalar benchmark. Analytical polarization bounds are derived in Section~\ref{sec:analysis}, and array design is developed in Section~\ref{sec:design}. Finally, Sections~\ref{sec:numerical} and~\ref{sec:conclusion} present the numerical results and conclusions, respectively, with proofs deferred to the Appendices.

\emph{Notations:} For a complex value $a$, $\operatorname{Re}\{a\}$,
$\angle a$ and $\abs{a}$ represent the real part, phase and magnitude of $a$,
respectively. Bold upright symbols denote vectors and matrices, and a hat
represents a unit vector. $\norm{\vect x}$
denotes the $2$-norm of vector $\vect x$. $(\cdot)^{*}$, $(\cdot)^{\trans}$
and $(\cdot)^{\herm}$ denote the conjugate, transpose and Hermitian
operators, respectively. $\jj=\sqrt{-1}$ is the imaginary unit,
$\lfloor\cdot\rfloor$ denotes the floor operation, and $\triangleq$ means
equality by definition. $\sinc(x)\triangleq\sin(\pi x)/(\pi x)$, and geometric angles are in degrees.

\section{System Model}
\label{sec:model}

In this section, we present the geometry and signal chain of the jointly rotatable RAQR array, derive its exact and far-field channels from the dyadic Green's function, and introduce the scalar benchmark, noise model and array pattern.

\begin{figure}[t]
  \centering
  \includegraphics[width=\columnwidth]{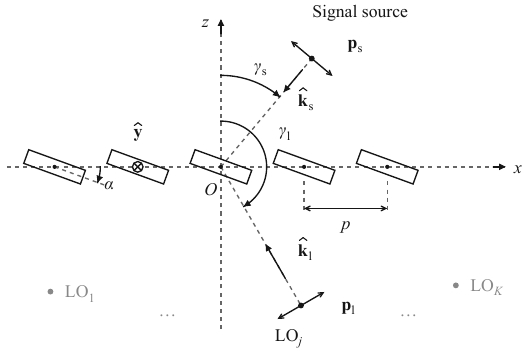}
  \caption{Geometry in the $x$--$z$ plane, with angles measured from
  $+\uvec z$ toward $+\uvec x$. One of the $K$ fixed LO ports is active
  at a time; all cells share the rotation $\alpha$. The
  polarizations lie in the plane, transverse to the
  propagation directions.}
  \label{fig:geometry}
\end{figure}

\subsection{Geometry}
\label{subsec:geometry}

All geometry lies in the $x$--$z$ plane of Fig.~\ref{fig:geometry}, with array
axis $\uvec x$ and boresight $+\uvec z$. For a generic angle $\phi$ measured
clockwise from $+\uvec z$ toward $+\uvec x$, we define the unit vector
\begin{equation}
  \vect a(\phi)\triangleq
  \begin{bmatrix}\sin\phi&0&\cos\phi\end{bmatrix}^{\trans},
  \label{eq:source-side-direction}
\end{equation}
so that a wave arriving from direction $\phi$ propagates along $-\vect a(\phi)$.
The steering angle $\gs$ and LO direction $\gl$ in Fig.~\ref{fig:geometry}, and
the cell-axis angle $\theta$ defined below, follow this convention modulo
$360\degree$.

One source is served at a time at $\vect r_{\mathrm s}=R\,\vect a(\gs)$, with
$\gs\in[-\Phi,\Phi]$ ($\Phi$ the sector half-width) and propagation direction
$\ks=-\vect a(\gs)$. Its unit-norm current is transverse to the line of sight,
with polarization angle $\psi\in[-90\degree,90\degree]$:
\begin{equation}
  \vect p_{\mathrm s}\triangleq\cos\psi\,\vect a(\gs+90\degree)
  +\sin\psi\,\uvec y .
  \label{eq:source-polarization}
\end{equation}
In-plane polarization ($\psi=0\degree$) is the main case, while
$\abs{\psi}=90\degree$ is polarization along the rotation axis $\uvec y$; this
source radiates the same amplitude toward the array from every direction.

Each LO is a plane wave from the rear half-space, $\gl\in[90\degree,270\degree]$,
with propagation direction $\kl=-\vect a(\gl)$ and in-plane unit-norm
polarization
\begin{equation}
  \vect p_{\mathrm l}\triangleq\vect a(\gl+90\degree).
  \label{eq:lo-polarization}
\end{equation}
Define the coverage center of the LO as
\begin{equation}
  m\triangleq180\degree-\gl\in[-90\degree,\,90\degree],
  \label{eq:coverage-centre}
\end{equation}
so $m=0\degree$ corresponds to an LO straight behind the array and
$m=\pm90\degree$ to an LO at endfire. A fixed layout is a set
$\mathcal M=\{m_1,\dots,m_K\}$ of LO ports, of which
one is active at a time.

The array consists of $N$ cells of length $L=\ell\lambda$ on a uniform pitch
$p$. For $n\in\{0,\dots,N-1\}$ and $s\in[-L/2,L/2]$, the center and interior
points of cell $n$ are
\begin{equation}
  \vect r_n\triangleq\Bigl(n-\tfrac{N-1}{2}\Bigr)p\,\uvec x,\qquad
  \vect r_n(s)\triangleq\vect r_n+s\,\uvec u ,
  \label{eq:cell-points}
\end{equation}
where the common cell axis $\uvec u$ rotates by the rotation angle
$\alpha$ within the rotation range $\abs{\alpha}\le A$ (total width
$2A$):
\begin{equation}
  \uvec u(\theta)\triangleq\vect a(\theta),\qquad
  \theta=90\degree+\alpha,\qquad\abs{\alpha}\le A .
  \label{eq:cell-axis-and-travel}
\end{equation}
At $\alpha=0\degree$ the cells lie in the flat orientation along
$+\uvec x$; positive $\alpha$ rotates the axis clockwise toward $-\uvec z$ in
Fig.~\ref{fig:geometry}, and $A\ge0$ is the maximum rotation angle. The
probe and coupling beams propagate along $\uvec u$ and are polarized along
$\uvec y$, so their polarization does not change with $\alpha$.

\subsection{Signal and LO fields}
\label{subsec:fields}

Let $x\in\mathbb C$ be the narrowband source symbol and
$\Gdyad(\cdot,\cdot;k)$ the free-space dyadic Green's function under the
$e^{+\jj\omega t}$ convention. The source current $\vect p_{\mathrm s}x$
produces at $\vect r_n(s)$ of \eqref{eq:cell-points} the complex analytic
phasor (whose real part is the physical field)
\begin{equation}
  \overline{\vect E}_n(s)\triangleq
  \Gdyad(\vect r_n(s),\vect r_{\mathrm s};k_{\mathrm s})\,
  \vect p_{\mathrm s}\,x ,
  \label{eq:source-field}
\end{equation}
in which $x$ absorbs the factor $-\jj\omega\mu_0$.
Defining the projected kernel
\begin{equation}
  a_n(s)\triangleq\vect p_{\mathrm l}^{\herm}
  \Gdyad(\vect r_n(s),\vect r_{\mathrm s};k_{\mathrm s})\,\vect p_{\mathrm s},
  \label{eq:projected-kernel}
\end{equation}
the signal component along $\vect p_{\mathrm l}$ is
$\vect p_{\mathrm l}^{\herm}\overline{\vect E}_n(s)=a_n(s)\,x$.

With position-independent complex amplitude $E_{\mathrm l,0}\in\mathbb C$, the
analytic LO field is
\begin{equation}
  \overline{\vect E}_{\mathrm l}(t,\vect r)\triangleq
  E_{\mathrm l,0}\,\vect p_{\mathrm l}\,e^{\jj\omega_{\mathrm l}t}\,
  e^{-\jj k_{\mathrm l}\kl\cdot\vect r} .
  \label{eq:lo-field}
\end{equation}
With intra-cell direction cosine $\mu_{\mathrm l}\triangleq\kl\cdot\uvec u$
and $\vect p_{\mathrm l}^{\herm}\vect p_{\mathrm l}=1$, its component along
$\vect p_{\mathrm l}$ at $\vect r_n(s)$ is
\begin{equation}
  E^{(p)}_{\mathrm l,n}(t,s)
  =E_{\mathrm l,0}\,
  \underbrace{e^{\jj\omega_{\mathrm l}t}}_{\text{carrier}}\,
  \underbrace{e^{-\jj k_{\mathrm l}\kl\cdot\vect r_n}}_{\text{cell center}}\,
  \underbrace{e^{-\jj k_{\mathrm l}\mu_{\mathrm l}s}}_{\text{intra-cell}} ,
  \label{eq:projected-lo-field}
\end{equation}
where demodulation removes the carrier, the cell-center phase is uniform over
the cell, and the intra-cell phase enters the axial integral below. The
magnitude $\abs{E_{\mathrm l,0}}$ sets the LO Rabi frequency
\begin{equation}
  \Omega_{\mathrm l}\triangleq\frac{\mu_{34}}{\hbar}\abs{E_{\mathrm l,0}},
  \label{eq:lo-rabi-frequency}
\end{equation}
with effective dipole moment $\mu_{34}$ introduced next.

\subsection{Atomic readout}
\label{subsec:readout}

The vapor is cesium on the ladder $\lvert1\rangle=6S_{1/2}$,
$\lvert2\rangle=6P_{3/2}$, $\lvert3\rangle=47D_{5/2}$,
$\lvert4\rangle=48P_{3/2}$, with the LO and signal near the $6.9458$~GHz
transition $\lvert3\rangle\leftrightarrow\lvert4\rangle$. Because the optical
beams are polarized along $\uvec y$ and the RF field lies in the $x$--$z$
plane, several magnetic sublevels are coupled. Instead of modeling their
full sublevel dynamics, we represent the response by a four-level model in
which $\mu_{34}$ is an effective dipole moment at this fixed optical--LO
polarization angle. With probe and coupling Rabi frequencies
$\Omega_{\mathrm p}$, $\Omega_{\mathrm c}$ and cumulative detunings
$\Delta_2$, $\Delta_3$, $\Delta_4$, the rotating-wave Hamiltonian
is~\cite{cui2026theory,jing2020superhet}
\begin{equation}
  \frac{\vect H}{\hbar}=
  \begin{pmatrix}
    0 & \tfrac12\Omega_{\mathrm p} & 0 & 0\\[2pt]
    \tfrac12\Omega_{\mathrm p} & -\Delta_2 & \tfrac12\Omega_{\mathrm c} & 0\\[2pt]
    0 & \tfrac12\Omega_{\mathrm c} & -\Delta_3 & \tfrac12\widetilde\Omega^{*}\\[2pt]
    0 & 0 & \tfrac12\widetilde\Omega & -\Delta_4
  \end{pmatrix},
  \label{eq:surrogate-hamiltonian}
\end{equation}
where the complex RF coupling along $\vect p_{\mathrm l}$ combines the LO and
the projected analytic signal
$E^{(p)}_{\mathrm s}\triangleq\vect p_{\mathrm l}^{\herm}\overline{\vect E}_{\mathrm s}$:
\begin{equation}
  \widetilde\Omega(t,s)\triangleq\frac{\mu_{34}}{\hbar}
  \bigl[E^{(p)}_{\mathrm l}(t,s)+E^{(p)}_{\mathrm s}(t,s)\bigr],
  \label{eq:total-coupling}
\end{equation}
whose conjugate entry at $(3,4)$ carries the signal phase into the atomic
dynamics. The signal component orthogonal to $\vect p_{\mathrm l}$ does not
enter \eqref{eq:total-coupling}. In a bias-free heterodyne Rydberg mixer,
orthogonally polarized fields produce no
beat~\cite{yin2024orthogonal}, and the signal mixes only with its projection on
the LO polarization~\cite{wang2023polarization}. For a $J=0\to1$ transition,
the first-order heterodyne term equals that projection
exactly~\cite{elgee2024polarimetry}.

In the quasi-steady-state limit, the signal--LO beat is slow compared with the
atomic dynamics, so the probe-power attenuation coefficient $\chi$ follows the
instantaneous steady state of \eqref{eq:surrogate-hamiltonian} and depends on
$\widetilde\Omega$ only through
$\abs{\widetilde\Omega}$~\cite{cui2026theory,jing2020superhet}. The LO alone
therefore sets the operating point \eqref{eq:lo-rabi-frequency}. Its attenuation $\chi_{\mathrm l}=2k_{\mathrm p}n_0\mu_{12}^2\operatorname{Im}\{\bar\rho_{12}(\Omega_{\mathrm l})\}/(\varepsilon_0\hbar\Omega_{\mathrm p})$ and slope $\dot\chi_{\mathrm l}\triangleq\dd\chi/\dd\Omega_{\mathrm l}$ at $\Omega_{\mathrm l}$ ($\RTChiVal\text{ m}^{-1}$ and $\RTChiDot\times10^{-7}$~s/m under Table~\ref{tab:sim-params}, with $n_0=\RTDensityExp\times10^{15}\text{ m}^{-3}$, the vapor density times the ground hyperfine fraction $9/16$) are computed from the Lindblad master equation of \eqref{eq:surrogate-hamiltonian} (with decay $\Gamma_{2,3,4}$, transit rate $\gamma_{\mathrm t}$, and laser linewidths), averaged over the Maxwellian velocity distribution under counter-propagating Doppler shifts~\cite{jing2020superhet,cui2026theory}.

Let $I_{\mathrm{in}}=q_{\mathrm e}\eta_{\mathrm{PD}}\lambda_{\mathrm p}P_{\mathrm p}/(hc)$ be the input probe photocurrent ($\eta_{\mathrm{PD}}$ the photodiode quantum efficiency) and define the readout coefficient
\begin{equation}
  \kappa\triangleq I_{\mathrm{in}}\,e^{-\chi_{\mathrm l}L}\,
  \dot\chi_{\mathrm l}\,\frac{\mu_{34}}{\hbar} .
  \label{eq:readout-coefficient}
\end{equation}
For a weak signal, $\norm{\overline{\vect E}_{\mathrm s}}\ll\abs{E_{\mathrm l,0}}$,
a first-order expansion about $\Omega_{\mathrm l}$~\cite{jing2020superhet}
integrated along cell $n$~\cite{cui2026theory} gives the small-signal
photocurrent
\begin{equation}
  \Delta i_n(t)=-\kappa\int_{-L/2}^{L/2}\operatorname{Re}\Bigl\{
  E^{(p)}_{\mathrm s,n}(t,s)\,
  e^{-\jj\angle E^{(p)}_{\mathrm l,n}(t,s)}\Bigr\}\dd s ,
  \label{eq:mixing-photocurrent}
\end{equation}
in which both fields are components along $\vect p_{\mathrm l}$. Consequently,
the readout axis is fixed by $\vect p_{\mathrm l}$ and
does not rotate with the cell. The weak-signal condition
$\norm{\overline{\vect E}_{\mathrm s}}\ll\abs{E_{\mathrm l,0}}$ applies to the
entire incident signal field, not only to its projection, which vanishes at a
cross-polarization null.

\subsection{Demodulation and the exact channel}
\label{subsec:exact-channel}

By \eqref{eq:source-field} and \eqref{eq:projected-kernel},
$E^{(p)}_{\mathrm s,n}(t,s)=a_n(s)\,x\,e^{\jj\omega_{\mathrm s}t}$. With
intermediate angular frequency
$\omega_\delta\triangleq\omega_{\mathrm s}-\omega_{\mathrm l}$ and the LO
phase \eqref{eq:projected-lo-field}, the integrand of
\eqref{eq:mixing-photocurrent} becomes
\begin{equation}
  E^{(p)}_{\mathrm s,n}e^{-\jj\angle E^{(p)}_{\mathrm l,n}}
  =a_n(s)\,x\,e^{\jj\omega_\delta t}\,
  e^{+\jj k_{\mathrm l}\kl\cdot\vect r_n}\,
  e^{+\jj k_{\mathrm l}\mu_{\mathrm l}s}\,
  e^{-\jj\angle E_{\mathrm l,0}} .
  \label{eq:mixing-product}
\end{equation}
Let $T$ be an integer number of periods of $\omega_\delta$ ($B\triangleq1/T$),
and define the complex intermediate-frequency output
\begin{equation}
  y_n\triangleq\frac{2}{T}\int_0^{T}\Delta i_n(t)\,
  e^{-\jj\omega_\delta t}\,\dd t .
  \label{eq:if-demodulation}
\end{equation}
Since $\frac2T\int_0^T\operatorname{Re}\{Ce^{\jj\omega_\delta t}\}
e^{-\jj\omega_\delta t}\dd t=C$ for any $C\in\mathbb C$,
\eqref{eq:mixing-photocurrent}--\eqref{eq:if-demodulation} yield, after adding
receiver noise $v_n$, $y_n=h_nx+v_n$ with complex calibration
\begin{equation}
  \eta\triangleq-\kappa\,e^{-\jj\angle E_{\mathrm l,0}}
  \label{eq:complex-calibration}
\end{equation}
and exact finite-length channel
\begin{equation}
  \begin{aligned}
    h_n={}&\eta\,e^{+\jj k_{\mathrm l}\kl\cdot\vect r_n}\\
    &\times\int_{-L/2}^{L/2}
    \vect p_{\mathrm l}^{\herm}
      \Gdyad(\vect r_n(s),\vect r_{\mathrm s};k_{\mathrm s})
      \vect p_{\mathrm s}\,
    e^{+\jj k_{\mathrm l}s\mu_{\mathrm l}}\,\dd s .
  \end{aligned}
  \label{eq:exact-channel}
\end{equation}
Because the LO is read along its own polarization, $\Omega_{\mathrm l}$ in
\eqref{eq:lo-rabi-frequency}, and hence $\kappa$ and $\eta$, is independent of
the cell index, rotation angle and active LO; the
cell-axis angle affects \eqref{eq:exact-channel} through the integration
path $\uvec u$ and direction cosine $\mu_{\mathrm l}$.

\subsection{Far-field channel}
\label{subsec:far-field}

Let $D\triangleq(N-1)p+L$ bound the sampled aperture extent and
$\mathcal R_n(s)\triangleq\norm{\vect r_n(s)-\vect r_{\mathrm s}}$. Four
far-field conditions reduce \eqref{eq:exact-channel} in closed form, as
derived in Appendices~\ref{app:finite-length} and~\ref{app:cell-centre}. First,
under $D/R\ll1$, the distance and direction outside the propagation phase of
the dyad are approximated at the array center, i.e., $1/\mathcal R_n(s)\simeq1/R$ and
$[\vect r_n(s)-\vect r_{\mathrm s}]/\mathcal R_n(s)\simeq\ks$. Second,
expanding $\mathcal R_n(s)$ to second order in $D/R$ yields a quadratic phase
error of at most $k_{\mathrm s}D^2/(8R)$~\cite{bjornson2021primer}, as shown
in Appendix~\ref{app:finite-length}. Under $k_{\mathrm s}D^2/(8R)\ll1$,
wavefront curvature is negligible and the kernel \eqref{eq:projected-kernel}
varies along each cell only through a linear axial phase:
\begin{equation}
  a_n(s)\simeq a_n(0)\,e^{-\jj k_{\mathrm s}\mu_{\mathrm s}s},\qquad
  \mu_{\mathrm s}\triangleq\ks\cdot\uvec u .
  \label{eq:cell-local-plane-wave}
\end{equation}
By \eqref{eq:source-side-direction} and \eqref{eq:cell-axis-and-travel},
$\mu_{\mathrm s}=-\cos(\theta-\gs)$ and $\mu_{\mathrm l}=-\cos(\theta-\gl)$,
defining the longitudinal phase mismatch
\begin{equation}
  \Delta\mu\triangleq\mu_{\mathrm s}-\mu_{\mathrm l}
  =\cos(\theta-\gl)-\cos(\theta-\gs).
  \label{eq:phase-mismatch-definition}
\end{equation}
Third, when $\abs{k_{\mathrm s}-k_{\mathrm l}}D\ll1$, a common aperture
wavenumber $k_{\mathrm s}\approx k_{\mathrm l}=k\triangleq2\pi/\lambda$ can be used.
Integrating the linear axial phase \eqref{eq:cell-local-plane-wave} against
the intra-cell LO phase in \eqref{eq:exact-channel} gives the sinc
response~\cite{cui2026theory}
\begin{equation}
  \int_{-L/2}^{L/2}a_n(s)\,e^{+\jj k_{\mathrm l}\mu_{\mathrm l}s}\dd s
  \simeq a_n(0)\,L\sinc(\ell\Delta\mu),
  \label{eq:sinc-gate}
\end{equation}
where $\Delta\mu=0$ corresponds to coherent mixing along the entire cell.
Fourth, for $k_{\mathrm s}R\gg1$, the $1/R^2$ and $1/R^3$ near-field dyad
terms become negligible, leaving the transverse radiating projector
$\Iden-\ks\ks^{\trans}$~\cite{dardari2020surfaces,mishchenko2018sources}, as
shown in Appendix~\ref{app:cell-centre}. Because this transverse projector stays
constant across the cell length in the far field, the polarization projection
factors out of the spatial integral in \eqref{eq:exact-channel} and only the phase factor remains inside the integral. Using $\ks^{\trans}\vect p_{\mathrm s}=0$
and $\vect p_{\mathrm l}^{\herm}\uvec y=0$ from
\eqref{eq:source-polarization}--\eqref{eq:lo-polarization}, the resulting
polarization factor is
\begin{equation}
  F\triangleq\vect p_{\mathrm l}^{\herm}
  \bigl(\Iden-\ks\ks^{\trans}\bigr)\vect p_{\mathrm s}
  =\vect p_{\mathrm l}^{\herm}\vect p_{\mathrm s}
  =\cos\psi\,\cos(\gl-\gs),
  \label{eq:polarization-factor}
\end{equation}
where $\cos\psi$ is the in-plane fraction of the incident polarization and
$\cos(\gl-\gs)$ its projection onto $\vect p_{\mathrm l}$. Combining
\eqref{eq:sinc-gate} with the cell-center kernel \eqref{eq:cell-centre-kernel} of
Appendix~\ref{app:cell-centre} in \eqref{eq:exact-channel} yields the dyadic model,
\begin{equation}
  h_n\simeq\eta\,\frac{L\,e^{-\jj kR}}{4\pi R}\,
  F\,\sinc(\ell\,\Delta\mu)\,
  e^{-\jj k(\ks-\kl)\cdot\vect r_n},
  \label{eq:far-field-channel}
\end{equation}
in which the rotation angle enters only through $\Delta\mu$, while $F$ and
$\eta$ are independent of it.

\subsection{Dyadic and scalar model}
\label{subsec:scalar}

To isolate polarization effects, we define the scalar model
$h^{\mathrm{sc}}_n$ by setting $F=1$ in \eqref{eq:far-field-channel},
\begin{equation}
  h^{\mathrm{sc}}_n\triangleq\eta\,\frac{L\,e^{-\jj kR}}{4\pi R}\,
  \sinc(\ell\,\Delta\mu)\,e^{-\jj k(\ks-\kl)\cdot\vect r_n},
  \label{eq:scalar-channel}
\end{equation}
retaining both the phase-matching factor and the array phase. The approximation $F=1$ holds for a $\uvec y$-polarized signal and LO (by the first form of \eqref{eq:polarization-factor}), but not in the scan plane where transverse polarization turns with direction. Because uncontrolled or dual-polarized links carry an in-plane component read only by an in-plane LO, we investigate the in-plane case below and compare $\abs{F\sinc(\ell\Delta\mu)}$ with $\abs{\sinc(\ell\Delta\mu)}$.

\subsection{Noise, signal-to-noise ratio and rate}
\label{subsec:noise}

Following~\cite{gong2026raqr,chen2026harnessing}, we retain four noise sources in two-sided photocurrent power spectral density: photon shot noise $S_{\mathrm{psn}}=q_{\mathrm e}I_{\mathrm{in}}e^{-\chi_{\mathrm l}L}$, quantum projection noise $S_{\mathrm{qpn}}=\tfrac12(\kappa LU_{\mathrm{sql}})^2$ with $U_{\mathrm{sql}}=\hbar/(\mu_{34}\sqrt{N_{\mathrm a}T_2})$, electronics thermal noise $S_{\mathrm{itn}}=2k_{\mathrm B}T_{\mathrm e}/R_{\mathrm L}$, and equilibrium BBR. The first three are white and independent across cells ($S_{\mathrm{cell}}=S_{\mathrm{psn}}+S_{\mathrm{qpn}}+S_{\mathrm{itn}}$). With $\sigma_E^2=Z_0k_{\mathrm B}T_{\mathrm{env}}\omega_{\mathrm l}^2/(3\pi c^2)$ and the free-space correlation kernel $\vect K(\Delta\vect r)=[j_0(u)-\tfrac12j_2(u)]\Iden+\tfrac32j_2(u)\,\Delta\vect r\,\Delta\vect r^{\trans}/\norm{\Delta\vect r}^2$ (with spherical Bessel functions $j_0,j_2$ of $u=k_{\mathrm l}\norm{\Delta\vect r}$)~\cite{cui2026theory,dardari2020surfaces}, folding both RF sidebands gives $[\vect R_{\mathrm{bbr}}]_{n,n'}=2\kappa^2\sigma_E^2\operatorname{Re}\{e^{\jj k_{\mathrm l}\kl\cdot(\vect r_n-\vect r_{n'})}\iint_{-L/2}^{L/2}\vect p_{\mathrm l}^{\herm}\vect K(\vect r_n(s)-\vect r_{n'}(s'))\vect p_{\mathrm l}\,e^{\jj k_{\mathrm l}\mu_{\mathrm l}(s-s')}\,\dd s\,\dd s'\}$. After \eqref{eq:if-demodulation}, $\vect y=\vect hx+\vect v$ stacks $y_n=h_nx+v_n$ over the $N$ cells, $\vect v$ has covariance $4B\,\vect R_{\mathrm w}$ ($\vect R_{\mathrm w}\triangleq\vect R_{\mathrm{bbr}}+S_{\mathrm{cell}}\Iden$), and whitening combining $\vect w\propto\vect R_{\mathrm w}^{-1}\vect h$ gives $\mathrm{SNR}_{\mathrm{full}}=\abs{x}^2\vect h^{\herm}\vect R_{\mathrm w}^{-1}\vect h/(4B)$.

Under the far-field conditions and white noise alone, the array reduces to a
single-cell design problem. Since all cells share the
active LO and rotation angle, $F$ and $\Delta\mu$ in
\eqref{eq:far-field-channel} do not depend on $n$, so $h_n$ equals
$F\sinc(\ell\Delta\mu)$ times the array phase. Maximal-ratio combining for incident field amplitude $E_{\mathrm s,0}=\abs{x}/(4\pi R)$ yields
\begin{equation}
  \mathrm{SNR}=N\,\mathrm{SNR}_1(\ell)\,\abs{F\sinc(\ell\Delta\mu)}^2 ,
  \label{eq:snr}
\end{equation}
where
$\mathrm{SNR}_1(\ell)\triangleq(\kappa LE_{\mathrm s,0})^2/(4B\,S_{\mathrm{cell}})$
is the matched, fully polarized single-cell SNR, invariant to the LO and
rotation angle. Because every cell shares the same optimal rotation, a
common rotation angle incurs no SNR loss relative to per-cell rotation. 
The achievable rate is $\log_2(1+\mathrm{SNR})$ bit per complex channel use. Both
\eqref{eq:exact-channel} and $\vect R_{\mathrm{bbr}}$ are retained in Section~\ref{sec:numerical} to verify the far-field and white-noise assumptions.

\subsection{Array pattern}
\label{subsec:pattern}

When the array is steered toward $\gs$ using the active LO, rotation angle
and maximal-ratio weights of \eqref{eq:snr}, it follows from
\eqref{eq:far-field-channel} that an interfering source of the same amplitude
at angle $\gamma$ (with $\delta\triangleq\sin\gamma-\sin\gs$) produces the
relative combined power
\begin{equation}
  P(\gamma;\gs)\triangleq
  \underbrace{\abs{\frac{F(\gamma)\,\sinc[\ell\Delta\mu(\gamma)]}
                        {F(\gs)\,\sinc[\ell\Delta\mu(\gs)]}}^{2}}_{\text{element}}\,
  \underbrace{\abs{\frac{\sin(\pi Np\,\delta/\lambda)}
                        {N\sin(\pi p\,\delta/\lambda)}}^{2}}_{\text{array factor}} ,
  \label{eq:pattern}
\end{equation}
where $F(\cdot)$ and $\Delta\mu(\cdot)$ are evaluated for the active LO and
rotation angle. The array factor equals one at $\sin\gamma=\sin\gs+q\lambda/p$
($q\in\mathbb Z$): $q=0$ is the main beam and $q\ne0$ are grating lobes.
Because rotating cells cannot be placed closer than their own length,
$p>L\ge\lambda$, so at least one grating lobe lies inside the visible region
$\abs{\sin\gamma}\le1$ at every steering angle. In conventional arrays
the pitch keeps grating lobes outside the visible region. Here the pitch is
constrained by cell length, so visible grating lobes can be suppressed only
through the element factor of \eqref{eq:pattern}, shaped by the cell rotation
and LO.

\section{Polarization Analysis}
\label{sec:analysis}

The closed-form results below depend only on $F$ and $\sinc(\ell\Delta\mu)$,
independent of the atomic response and noise model.

\subsection{Phase matching}
\label{subsec:phase-matching}

Substituting \eqref{eq:coverage-centre} and \eqref{eq:cell-axis-and-travel}
in \eqref{eq:phase-mismatch-definition} gives
$\cos(\theta-\gl)=\sin(\alpha+m)$ and $\cos(\theta-\gs)=\sin(\gs-\alpha)$, and
the sum-to-product identity yields
\begin{equation}
  \Delta\mu=2\cos\frac{\gs+m}{2}\,\sin(\alpha-\alpha^{\star}),
  \qquad
  \alpha^{\star}\triangleq\frac{\gs-m}{2} .
  \label{eq:mismatch-factored}
\end{equation}
Exact phase matching ($\Delta\mu=0$) occurs at the matched rotation
angle $\alpha=\alpha^{\star}$ (equivalently $\gl=2\theta-\gs$), which is
admissible ($\abs{\alpha^{\star}}\le A$) on the matching interval
\begin{equation}
  \abs{\gs-m}\le2A ,
  \label{eq:matching-interval}
\end{equation}
of half-width $2A$ centered on $m$. Covering $[-\Phi,\Phi]$ with $K$ LOs thus
requires $4KA\ge2\Phi$, i.e.,
\begin{equation}
  A\ge\frac{\Phi}{2K},
  \label{eq:coverage-travel}
\end{equation}
attained by the equipartition layout $m_j=-\Phi+(2j-1)\Phi/K$, $j=1,\dots,K$.
This condition is identical in the scalar and dyadic models.

\subsection{Channel factorization}
\label{subsec:factorization}

\begin{proposition}[Factorization]
\label{prop:factorization}
Under the far-field conditions of Section~\ref{subsec:far-field}, for an LO
polarized in the plane, the exact channel \eqref{eq:exact-channel} reduces to
\begin{equation}
  h_n=F\,h^{\mathrm{sc}}_n,\qquad
  \abs{F}=\abs{\cos\psi}\,\abs{\cos(\gs+m)} ,
  \label{eq:factorization}
\end{equation}
where $F$ is independent of the rotation angle. At the matched rotation angle,
\begin{equation}
  \abs{F}=\abs{\cos\psi}\,\abs{\cos 2(\gs-\alpha)} .
  \label{eq:matched-branch-factor}
\end{equation}
\end{proposition}

\begin{IEEEproof}
Appendices~\ref{app:finite-length} and~\ref{app:cell-centre} reduce
\eqref{eq:exact-channel} to \eqref{eq:far-field-channel}, which is
$F\,h^{\mathrm{sc}}_n$ by \eqref{eq:scalar-channel}, with $F$
from \eqref{eq:polarization-factor} and $\gl=180\degree-m$. Neither depends on
$\theta$. At $\alpha=\alpha^{\star}$, \eqref{eq:mismatch-factored} gives
$m=\gs-2\alpha$, so $\gs+m=2(\gs-\alpha)$.
\end{IEEEproof}

\emph{Remark 1:} Proposition~\ref{prop:factorization} shows a conflict that
is absent from the scalar model. Under the scalar model, any matched LO
yields unit response, so a steerable LO would remove the need for cell
rotation. Under the dyadic model, turning the vapor cell modifies only the spatial
integration path and propagation delay ($\Delta\mu$), without rotating the
incident RF field vectors or the LO readout axis ($F$). Full polarization
($\abs F=1$, $\kl=-\ks$) requires $m=-\gs$, whereas phase matching requires
$m=\gs-2\alpha$. Both hold simultaneously if and only if the rotation range
satisfies $A\ge\abs{\gs}$ with $\alpha=\gs$ (cell axis perpendicular to the
line of sight). At smaller
rotation angles the matched LO suffers polarization loss, and at
$\gs+m=\pm90\degree$ the matched response vanishes.

\begin{corollary}[Mirror rule]
\label{cor:mirror}
LO $m$ is fully polarized for the steering angle $\gs=-m$, the mirror image of its
coverage center about boresight, and it can be matched there if and only if
$\abs m\le A$.
\end{corollary}

\begin{IEEEproof}
By \eqref{eq:mismatch-factored} the matched rotation angle for $\gs=-m$ is
$\alpha^{\star}=-m$.
\end{IEEEproof}

Phase matching centers an LO's coverage on $m$, whereas polarization alignment peaks at $-m$, so an LO with $m\ne0$ is matched over weakly polarized angles unless $A\ge\abs m$.

\subsection{Polarization floor of the rotation range}
\label{subsec:floor}

Consider the sector $\abs{\gs}\le\Phi$, in-plane polarization ($\psi=0$), exact
phase matching, and a rear LO freely placed for each steering angle
($\abs m\le90\degree$), which yields an upper bound over all rear LO placements.
Define the best matched factor and its sector-wide worst value,
\begin{align}
  F^{\star}(\gs;A)&\triangleq
  \max_{\substack{\abs{\alpha}\le A\\ \abs{\gs-2\alpha}\le90\degree}}
  \abs{\cos 2(\gs-\alpha)},
  \label{eq:free-lo-factor}\\
  F_{\min}(A)&\triangleq\min_{\abs{\gs}\le\Phi}F^{\star}(\gs;A),
  \label{eq:floor-definition}
\end{align}
where $\abs{\gs-2\alpha}\le90\degree$ ensures $\abs m\le90\degree$ for the
matched LO.

\begin{proposition}[Polarization floor of the rotation range]
\label{prop:floor}
For $45\degree\le\Phi\le90\degree$, with
$A_{\mathrm b}\triangleq\tfrac32(\Phi-30\degree)$,
\begin{equation}
  F_{\min}(A)=
  \begin{cases}
    \sin 2A, & 0\le A\le22.5\degree,\\[2pt]
    \sin\!\bigl(30\degree+\tfrac{2A}{3}\bigr), & 22.5\degree\le A\le A_{\mathrm b},\\[2pt]
    \cos 2(\Phi-A), & A_{\mathrm b}\le A\le\Phi,\\[2pt]
    1, & A\ge\Phi .
  \end{cases}
  \label{eq:floor}
\end{equation}
The worst direction is $\abs{\gs}=45\degree$ in the first range,
$\abs{\gs}=30\degree+2A/3$ in the second and the sector edge in the third.
\end{proposition}

The proof is in Appendix~\ref{app:floor}. At small rotation ranges, the worst
direction is $45\degree$, where the matched factors at the two rotation limits
cross. In the middle regime, the rear-LO constraint $\abs m\le90\degree$ binds
because the optimal LO would otherwise lie beyond endfire. In the third
regime, the worst case occurs at the sector edge. For $\Phi=\PLSector\degree$, the breakpoints
are $A=22.5\degree$ and $A_{\mathrm b}=45\degree$, with floor values $\sin45\degree$ and
$\sin60\degree$. Because $F_{\min}(A)$ is continuous and strictly increasing
up to $A=\Phi$, \eqref{eq:floor} can be inverted.

\begin{corollary}[Rotation range needed]
\label{cor:range}
The smallest $A$ for which the floor \eqref{eq:floor} is at least
$c\in(0,1]$ is
\begin{equation}
  A(c)=
  \begin{cases}
    \tfrac12\arcsin c, & c\le\sin45\degree,\\[2pt]
    \tfrac32(\arcsin c-30\degree), & \sin45\degree\le c\le\sin\Phi,\\[2pt]
    \Phi-\tfrac12\arccos c, & c\ge\sin\Phi .
  \end{cases}
  \label{eq:range-needed}
\end{equation}
If $K$ fixed rear LOs match every steering angle of the sector with a matched
factor of at least $c$, the maximum rotation angle satisfies
\begin{equation}
  A\ge\max\Bigl\{\frac{\Phi}{2K},\,A(c)\Bigr\}.
  \label{eq:necessary-range}
\end{equation}
\end{corollary}

\begin{IEEEproof}
Each case of \eqref{eq:floor} is continuous and increasing in $A$; inverting
it gives \eqref{eq:range-needed}. The first term of
\eqref{eq:necessary-range} is \eqref{eq:coverage-travel}. The second holds
because a fixed LO is one of the placements over which
\eqref{eq:free-lo-factor} maximizes.
\end{IEEEproof}

In \eqref{eq:necessary-range}, the two terms reflect coverage and polarization; the bound is necessary rather than sufficient because a fixed LO serves a finite interval, and since $A(c)$ is independent of $K$ ($A(c)=0$ in the scalar model), adding LO ports cannot reduce it.

When phase mismatch is tolerated, a freely placed LO still guarantees at least
$F_{\min}(A)$ at every cell length by retaining matched choices, while any
mismatched pair ($\Delta\mu\ne0$) has response at most
$1/(\pi\ell\abs{\Delta\mu})$. Since \eqref{eq:mismatch-factored} bounds
$\abs{\Delta\mu}\ge2\cos[(\Phi+90\degree)/2]\,\abs{\sin(\alpha-\alpha^{\star})}$,
mismatched contributions vanish as $\ell$ grows, so the worst response
converges to $F_{\min}(A)$. Thus, $F_{\min}(A)$ is the exact worst-case limit
for a long cell and a guaranteed lower bound that a short cell can exceed.

\subsection{Polarization upper bound of \texorpdfstring{$K$}{K} fixed LOs}
\label{subsec:plateau}

We next determine the worst-case performance achievable by $K$ fixed LOs when
the rotation range is unconstrained. For a layout $\mathcal M$ and maximum rotation angle $A$,
define the worst matched factor
\begin{equation}
  P_{\min}(\mathcal M,A)\triangleq\min_{\abs{\gs}\le\Phi}\;
  \max_{\substack{m\in\mathcal M\\ \abs{\gs-m}\le2A}}\abs{\cos(\gs+m)},
  \label{eq:worst-matched-factor}
\end{equation}
with the maximum over an empty set taken as zero.

\begin{proposition}[Polarization upper bound]
\label{prop:plateau}
Let $0<\Phi<90\degree$, $\psi=0$ and
$A_K\triangleq\Phi\bigl(1-\tfrac{1}{2K}\bigr)$. For every layout
$\mathcal M$ of $K$ rear LOs and every $A$,
\begin{equation}
  P_{\min}(\mathcal M,A)\le\cos\frac{\Phi}{K} ,
  \label{eq:plateau-bound}
\end{equation}
with equality if and only if $\mathcal M$ is the equipartition layout
$m_j=-\Phi+(2j-1)\Phi/K$ and $A\ge A_K$. The bound also holds for the worst
over the sector of
$\max_{m\in\mathcal M}\max_{\abs{\alpha}\le A}\abs{F\sinc(\ell\Delta\mu)}$,
at every cell length $\ell$. If $\Phi\ge45\degree$ and
$\Phi(1+1/K)\le90\degree$, then $F_{\min}(A_K)=\cos(\Phi/K)$.
\end{proposition}

The proof in Appendix~\ref{app:plateau} is a covering argument: each LO gives
at least $\cos\tau$ on a steering interval of width $2\tau$ about $-m$, and
$K$ such intervals must cover a sector of width $2\Phi$.

\emph{Remark 2:} Proposition~\ref{prop:plateau} has several implications.
Wider rotation cannot substitute for additional LO ports because
$\cos(\Phi/K)$ depends only on $K$, just as additional LO ports cannot replace
rotation under the floor \eqref{eq:floor}; by contrast, the scalar model
yields $1$ for any sector-matching layout. The equipartition layout exhibits
two operating regimes: at the minimum-rotation threshold $A=\Phi/(2K)$, each
LO serves the interval about its coverage center $m_j$ (where an outer LO's
null $\gs=90\degree-m_K$ can fall inside the sector, e.g., for
$\Phi=\PLSector\degree$ and $2\le K\le6$); at $A=A_K$, each LO instead serves
the interval about its mirror image $-m_j$, where it is best polarized.
Increasing $K$ lowers $\Phi/(2K)$ but raises $A_K$, so raising the
polarization upper bound requires both more LO ports and a wider rotation
range. Finally, whenever $\Phi\ge45\degree$ and $\Phi(1+1/K)\le90\degree$ (e.g.,
$\Phi=\PLSector\degree$, $K\ge2$), the point $(A_K,\cos(\Phi/K))$ lies on the
floor \eqref{eq:floor}, showing that Proposition~\ref{prop:floor} is tight
for fixed layouts.

In contrast, an unsuitable LO placement can leave a null that no rotation
range removes.

\begin{corollary}[Two endfire LOs]
\label{cor:endfire}
For LOs at $m=\pm90\degree$, $\abs F=\abs{\cos\psi}\,\abs{\sin\gs}$ at every
rotation angle. The response at boresight is zero for every rotation range
and every cell length.
\end{corollary}

\begin{IEEEproof}
Substitute $m=\pm90\degree$ in \eqref{eq:factorization}.
\end{IEEEproof}

By \eqref{eq:matching-interval}, this endfire pair covers a
$\pm\PLSector\degree$ sector once $A\ge45\degree$ and is therefore optimal
under the scalar model, despite having a null at boresight.

\section{Array Design}
\label{sec:design}

Based on Section~\ref{sec:analysis}, we formulate the beam control and design
objective, and derive the element pitch and optimal cell length on a finite
rail.
\subsection{Joint control of LO selection and cell rotation}
\label{subsec:control}

For each steering angle, the receiver selects the LO and admissible rotation
angle that maximize the response,
\begin{equation}
  G(\gs;\mathcal M,A)\triangleq
  \max_{m\in\mathcal M}\;\max_{\abs{\alpha}\le A}\;
  \abs{F\sinc(\ell\Delta\mu)} .
  \label{eq:tolerant-response}
\end{equation}
For a single LO, exact matching is optimal whenever feasible in both models
because $F$ is independent of $\alpha$ and $\abs{\sinc}\le1=\sinc(0)$.
For a fixed LO $m$, if clipping $\alpha^{\star}=(\gs-m)/2$ to $[-A,A]$ yields
$\abs{\sinc(\ell\Delta\mu)}\ge1/\pi$ (above all sinc sidelobes), the clipped
angle solves the inner maximization over $\alpha$ directly; otherwise, a
search over $\abs\alpha\le A$ is used. The outer maximization selects
the candidate LO yielding the largest product. When selecting among multiple
LOs, however, the two models differ. Any matched LO attains the scalar
optimum, but a better-polarized LO that cannot be matched within $\abs{\alpha}\le A$
can still yield a larger dyadic response. For instance, at
$\gs=\PLMapSteer\degree$ and $A=\PLMapTravel\degree$, the scalar model reaches
$\PLMapScalar$, while the dyadic model reaches $\PLMapVector$ at the rotation
limit using $m=\PLMapM\degree$ (whose matched angle $\PLMapMatched\degree$
lies outside the range), whereas every matched LO gives at most
$\abs{\cos2(\gs-A)}$ there. Hence, the control
\eqref{eq:tolerant-response} allows phase mismatch whenever it yields a higher
response.

\begin{proposition}[Optimal joint control structure]
\label{prop:control}
For a layout $\mathcal M$, a maximum rotation angle $A$ and a steering angle
$\gs$, let $(m^{\circ},\alpha^{\circ})$ maximize $\abs{F\sinc(\ell\Delta\mu)}$
over $m\in\mathcal M$ and $\abs\alpha\le A$. Then
$(m^{\circ},\alpha^{\circ})$ maximizes the SNR \eqref{eq:snr} over the same
set, and $\alpha^{\circ}$ maximizes $\abs{\sinc(\ell\Delta\mu)}$ for the LO
$m^{\circ}$. Under the control computed for the unperturbed model (the
nominal control), a common rotation offset acts on the
SNR through $\Delta\mu$ alone, and a common LO amplitude error through
$\mathrm{SNR}_1$ alone.
\end{proposition}

\begin{IEEEproof}
In \eqref{eq:snr}, $\mathrm{SNR}_1$ is independent of the LO and rotation
angle, and $F$ is independent of $\alpha$, so maximizing
$\abs{\sinc(\ell\Delta\mu)}$ for each $m$ yields the optimal rotation. A
rotation offset $\beta$ shifts $\theta\to\theta+\beta$ in
\eqref{eq:phase-mismatch-definition} only, while an LO amplitude error shifts
$\Omega_{\mathrm l}$ in $\mathrm{SNR}_1$ alone.
\end{IEEEproof}

\begin{algorithm}[t]
\caption{Joint LO selection and cell rotation}
\label{alg:control}
\begin{algorithmic}[1]
\Require steering angle $\gs$, layout $\mathcal M$, maximum rotation angle
  $A$, cell length $\ell$, rotation grid $\mathcal A\subset[-A,A]$ with
  $\pm A\in\mathcal A$
\Ensure active LO $m^{\circ}$ and rotation angle $\alpha^{\circ}$
\For{each $m\in\mathcal M$}
  \State $\alpha_m\gets$ clip $\alpha^{\star}=(\gs-m)/2$ to $[-A,A]$
  \State $g_m\gets\abs{\sinc(\ell\Delta\mu)}$ at $\alpha=\alpha_m$ by
    \eqref{eq:mismatch-factored}
  \If{$g_m<1/\pi$}
    \State $\alpha_m\gets$ maximizer of $\abs{\sinc(\ell\Delta\mu)}$ over
      $\{\alpha_m\}\cup\mathcal A$, and update $g_m$
  \EndIf
  \State $v_m\gets\abs F\,g_m$ with $\abs F$ from \eqref{eq:factorization}
\EndFor
\State $m^{\circ}\gets\arg\max_{m\in\mathcal M}v_m$, \quad
  $\alpha^{\circ}\gets\alpha_{m^{\circ}}$
\end{algorithmic}
\end{algorithm}

Algorithm~\ref{alg:control} requires at most $K(\abs{\mathcal A}+1)$ evaluations of $\abs{\sinc(\ell\Delta\mu)}$ per steering angle (using a $0.25\degree$ grid $\mathcal A$ below), is independent of $\psi$ since $\abs{\cos\psi}$ scales all LOs equally, and can be stored offline as a lookup table. As a baseline, scalar control maximizes $g_m$ alone in Algorithm~\ref{alg:control}, breaking ties among scalar-optimal LOs by smallest $\abs{\alpha_m}=\abs{\gs-m}/2$ (nearest coverage center), and is evaluated in the dyadic and full models.

\subsection{Design objective}
\label{subsec:objective}

The design objective is the worst nominal rate across a sector grid
$\mathcal S$ under control \eqref{eq:tolerant-response},
\begin{equation}
  R_{\min}(\mathcal M,A)\triangleq\min_{\gs\in\mathcal S}\;
  \log_2\bigl(1+\mathrm{SNR}(\gs)\bigr),
  \label{eq:objective}
\end{equation}
where $\mathcal S$ must resolve LO handovers, sector edges and polarization
nulls. We say that a fixed layout settles at the smallest $A$ in the
sweep for which $R_{\min}$ is within $0.01$~bit of its maximum over the sweep. We also report
the rate loss under a perturbation set $\mathcal P$ (common rotation offsets
$\beta$ and LO amplitude scale factors $\varsigma$, applied with nominal
control) and the peak unwanted
lobe of \eqref{eq:pattern} outside the first array-factor nulls.

\subsection{Pitch and cell length}
\label{subsec:pitch}

Each cell is housed in a rectangular enclosure of axial length $(\ell+e)\lambda$
and width $d\lambda$, where $e$ accommodates end-facet optical access for the
axial laser beams (with remote lasers and photodetector). Neighboring
enclosures do not collide at rotation $\alpha$ if $p\cos\alpha\ge(\ell+e)\lambda$
or $p\abs{\sin\alpha}\ge d\lambda$. These bounds meet at $\tan\abs\alpha=d/(\ell+e)$,
giving the collision-free pitch at all angles (required whenever
$A\ge\arctan[d/(\ell+e)]$) as the enclosure diagonal,
\begin{equation}
  p=\lambda\sqrt{(\ell+e)^2+d^2} .
  \label{eq:pitch}
\end{equation}
A rail of center span $W$ therefore holds
$N=\lfloor W/p\rfloor+1$ cells independently of $A$. Since $p>L\ge\lambda$,
grating lobes are visible, as discussed in Section~\ref{subsec:pattern}, and the
clearance $e$ both reduces $N$ and moves grating lobes closer to the main beam.

Because $N$ decreases with $p$, the optimal cell length on a finite rail differs from that
of a single cell. Under shot noise alone, $\kappa$ and $S_{\mathrm{psn}}$ each
contain a factor of $e^{-\chi_{\mathrm l}L}$, so
$\mathrm{SNR}_1\propto L^2e^{-\chi_{\mathrm l}L}$ peaks at optical depth
$\chi_{\mathrm l}L=2$~\cite{cui2026theory}. At a fixed per-cell optical input on a finite rail with
$N\approx W/p$ and $d\ll\ell+e$,
\begin{equation}
  N\,\mathrm{SNR}_1\propto\frac{\ell^2\exp(-\chi_{\mathrm l}L)}{\ell+e},
  \quad\text{largest at}\quad
  \chi_{\mathrm l}L=1+\frac{e}{\ell+e} ,
  \label{eq:rail-length}
\end{equation}
which equals one at $e=0$ and shifts toward two as $e$ grows because fewer cells fit on the rail. Under a fixed total optical power budget split equally across $N$ cells at matched intensity ($I_{\mathrm{in}}\propto1/N$), $N$ cancels under shot noise and $N\,\mathrm{SNR}_1\propto\ell^2\exp(-\chi_{\mathrm l}L)$ restores $\chi_{\mathrm l}L=2$.

\subsection{Design procedure}
\label{subsec:procedure}

Algorithm~\ref{alg:design} summarizes the design. Lines~1 and~2 depend
only on the geometry and hold for any atomic response, and the test in
Line~1 is exact by Proposition~\ref{prop:plateau}. Layouts are compared
through $\abs{F\sinc(\ell\Delta\mu)}$ rather than
$\abs{\sinc(\ell\Delta\mu)}$, which equals one for every matched LO.

\begin{algorithm}[t]
\caption{Array design procedure}
\label{alg:design}
\begin{algorithmic}[1]
\Require sector $\pm\Phi$, LO count $K$, target worst matched factor $c$,
  rail span $W$, enclosure size $d$, $e$, atomic parameters, candidate
  layouts, grid $\mathcal S$, sweep of $A$
\Ensure $\ell$, $p$, $N$ and, for each layout, its settled rotation range
  $A_{\mathrm{set}}$, worst rate and peak unwanted lobe
\State Stop if $c>\cos(\Phi/K)$ \eqref{eq:plateau-bound}, else add the
  equipartition layout to the candidates
\State Compute the necessary range $\max\{\Phi/(2K),A(c)\}$
  \eqref{eq:necessary-range}
\State Set $\ell$ near \eqref{eq:rail-length}, $p$ by \eqref{eq:pitch} and
  $N=\lfloor W/p\rfloor+1$
\For{each candidate layout $\mathcal M$}
  \State Compute $R_{\min}$ \eqref{eq:objective} at each swept $A$, with
    Algorithm~\ref{alg:control} at each $\gs\in\mathcal S$
  \State $A_{\mathrm{set}}\gets$ smallest swept $A$ with $R_{\min}$ within
    $0.01$~bit of its maximum
  \State At $A_{\mathrm{set}}$, check $P_{\min}\ge c$
    \eqref{eq:worst-matched-factor} and find the peak unwanted lobe of
    \eqref{eq:pattern}
\EndFor
\end{algorithmic}
\end{algorithm}

\section{Numerical Results}
\label{sec:numerical}

In this section, we numerically validate the analytical bounds and evaluate the achievable rate and array pattern of fixed LO layouts against the scalar benchmark.
Table~\ref{tab:sim-params} lists the nominal simulation parameters. Symmetric LO layouts are searched on a $2.5\degree$ grid, and five fixed layouts are swept in $A$ against the scalar model \eqref{eq:scalar-channel}: Layouts~I--III in Table~\ref{tab:layouts} (Layout~I adding endfire LOs to $\{0\}\degree$, and Layouts~II--III being the $K=2,3$ equipartition layouts), plus the unplotted references $\{0\}\degree$ and $\{-90,90\}\degree$.

\begin{table}[t]
  \centering
  \caption{Simulation Parameters}
  \label{tab:sim-params}
  \begin{tabular}{@{}ll@{}}
    \toprule
    Parameter & Value\\
    \midrule
    Service sector & $\pm\PLSector\degree$ ($\psi=0\degree$, $0.25\degree$ grid)\\
    Rotation sweep $A$ & $0\degree$--$60\degree$ (step $\RTTravelStep\degree$)\\
    Cell \& enclosure & $\ell=\RTEll$, $d=\RTWidth$, $e=\RTExtra$ (\RTExtraMm~mm)\\
    Array rail & span $\RTRail\lambda$, $p=\RTPitch\lambda$, $N=\RTCells$\\
    RF fields & $E_{\mathrm s,0}=\RTSignalField~\mu$V/m, $\abs{E_{\mathrm l,0}}=\RTLoField$~mV/m\\
    Bandwidth & $B=\RTBandwidth$~kHz\\
    Atom / RF line & Cs, $47D_{5/2}\to48P_{3/2}$, $\lambda=\RTLambdaCm$~cm\\
    Dipole / Rabi & $\mu_{34}=\RTMuAu\,ea_0$, $\Omega_{\mathrm{p,c,l}}/2\pi=\RTOmegaProbe,\RTOmegaCouple,\RTLoRabi$~MHz\\
    Decay $\Gamma_{2,3,4}/2\pi$ & \RTGammaTwo~MHz, \RTGammaThree~kHz, \RTGammaFour~kHz\\
    Dephasing$/2\pi$ & lasers \RTLaserLw~kHz, transit \RTTransit~kHz; zero detunings\\
    Optical lines & \RTLambdaProbeNm/\RTLambdaCoupleNm~nm; $\mu_{12,23}=\RTMuOneTwoAu,\RTMuTwoThreeAu\,ea_0$\\
    Cell input & probe \RTProbePower~$\mu$W, coupling \RTCouplePower~mW\\
    Beam / PD & $w_0=\RTBeamWaist$~mm, $\eta_{\mathrm{PD}}=\RTEtaPd$\\
    Vapor \& QPN & $\RTCellTemp\degree$C, $N_{\mathrm a}=\RTRydbergAtomsM\!\times\!10^6$, $T_2=\RTCoherenceUs\,\mu$s\\
    Env.\ \& load & $T_{\mathrm{env}}=\RTEnvTemp$~K; \RTLoadMOhm~M$\Omega$ at $T_{\mathrm e}=\RTElecTemp$~K\\
    Perturbations $\mathcal P$ & $\beta\in\{-1,0,+1\}\degree$, $\varsigma\in\{0.95,1,1.05\}$\\
    \bottomrule
  \end{tabular}
\end{table}

\subsection{Cell length selection}
\label{subsec:cell-length-results}

\begin{figure*}[t]
  \centering
  \includegraphics[width=\textwidth]{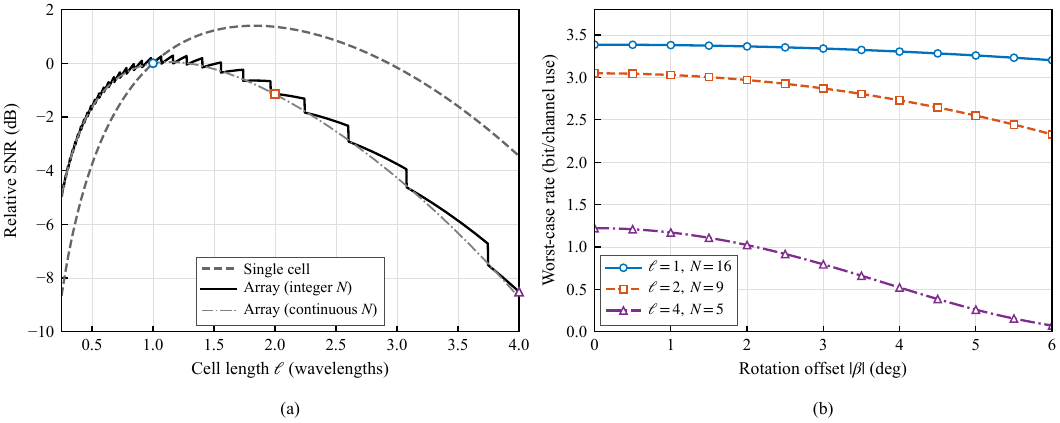}
  \caption{Cell-length selection at the nominal operating point. (a) Matched
  SNR relative to $\ell=\RTEll$ for one cell ($\mathrm{SNR}_1$) and for a
  $\RTRail\lambda$ rail ($N\,\mathrm{SNR}_1$, integer and unrounded $N$);
  markers indicate the lengths in (b). (b) Worst rate (bit per complex channel
  use) of $\{-40,0,40\}\degree$ at $A=\CLRange\degree$ versus common rotation
  offset under nominal control.}
  \label{fig:cell-length}
\end{figure*}

The cell length sets both the cell count and the selectivity of each cell, so
we fix it first.
Fig.~\ref{fig:cell-length} justifies the choice $\ell=\RTEll$, which gives
$\chi_{\mathrm l}L=\RTOptDepth$, close to the rail optimum
\eqref{eq:rail-length}. In Fig.~\ref{fig:cell-length}(a), the single-cell SNR peaks at
$\ell=\RTEllCellBest$, but on the finite rail $\ell=\RTEll$ stays within
\RTEllCountGain~dB of the peak matched SNR for integer $N$, whereas
$\ell=\RTEllLong$ leaves only \RTEllLongCells{} cells and loses
\RTEllLongLoss~dB at the per-cell input of Table~\ref{tab:sim-params} (\RTCoupleTotalW~W total coupling laser power for $N=\RTCells$ before optical losses); at a fixed total optical power, matched SNR instead peaks at $\ell=\RTEllTotBest$ (+\RTTotGain~dB). Fig.~\ref{fig:cell-length}(b) shows, however, that longer cells are
more sensitive to a common rotation offset $\beta$, because their
$\sinc(\ell\Delta\mu)$ main lobe is narrower. At a $\CLOffsetMax\degree$ offset, the
worst rate falls from \CLRateOne{} to \CLRateMaxOne{} bit at $\ell=1$ but from
\CLRateFour{} to \CLRateMaxFour{} bit at $\ell=4$. At fixed total power, $\ell=\RTEllLong$ attains \CLTotRateTwo{} bit without offset but falls below $\ell=1$ beyond $\abs\beta=\CLTotCross\degree$. Note that the polarization floor and upper bound hold for any $\ell$.

\subsection{Polarization floor and LO layout}
\label{subsec:layout-results}

\begin{figure*}[t]
  \centering
  \includegraphics[width=\textwidth]{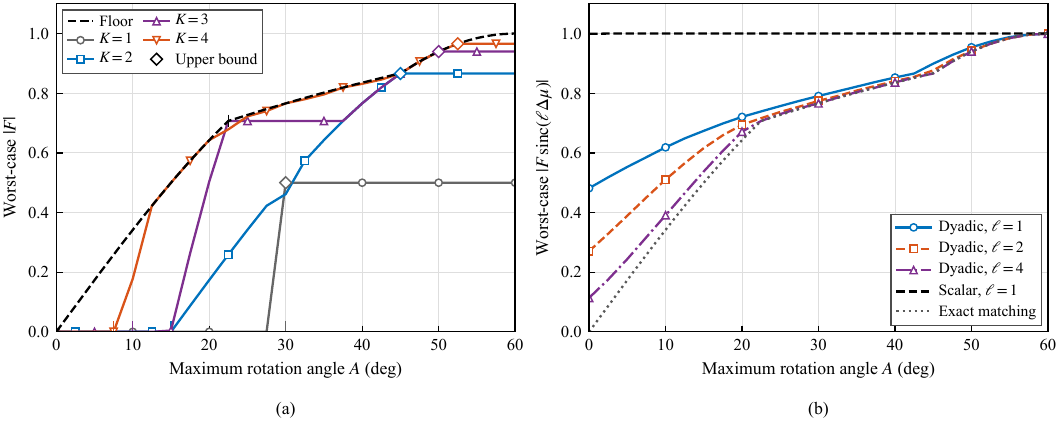}
  \caption{Fixed rear LO placement ($\pm\PLSector\degree$ sector, in-plane
  polarization). (a) Worst matched factor versus $A$: floor
  \eqref{eq:floor}, best symmetric fixed-$K$ layouts, coverage thresholds
  $A=\Phi/(2K)$ (ticks) and upper bounds $\cos(\Phi/K)$ at $A_K$ (diamonds).
  (b) Worst mismatch-tolerant response \eqref{eq:tolerant-response} for a dense
  LO bank at three cell lengths against the scalar model ($\ell=1$) and exact
  matching.}
  \label{fig:overview-placement}
\end{figure*}

We next check the bounds of Section~\ref{sec:analysis} and the effect of
allowing phase mismatch. For each $K$ and $A$, the layout search keeps the
symmetric layout with the largest worst matched factor
\eqref{eq:worst-matched-factor}.
Fig.~\ref{fig:overview-placement}(a) confirms that no symmetric fixed-$K$
layout exceeds the floor \eqref{eq:floor} and that only the equipartition
layout attains the upper bound $\cos(\Phi/K)$ of
Proposition~\ref{prop:plateau}, which it reaches at $A_K$. For a dense LO bank
placed on the $2.5\degree$ grid, approximating the freely placed LO of the
floor, Fig.~\ref{fig:overview-placement}(b) shows that
allowing phase mismatch raises
the worst response above the floor (dotted) at small $A$, reaching \PLDenseZeroOne{} at
$A=0\degree$ for $\ell=1$. Longer cells converge to the floor from above,
with an excess of at most \PLLongExcessMax{} at $\ell=\PLLongEll$. A
shorter cell has a wider sinc main lobe and thus tolerates larger phase
mismatch. By contrast, the
scalar model stays above \PLDenseScalarMin{} for all $A$ because a dense LO
bank substitutes for rotation when polarization is ignored.

\subsection{Beam control across the sector}
\label{subsec:control-results}

\begin{figure*}[t]
  \centering
  \includegraphics[width=\textwidth]{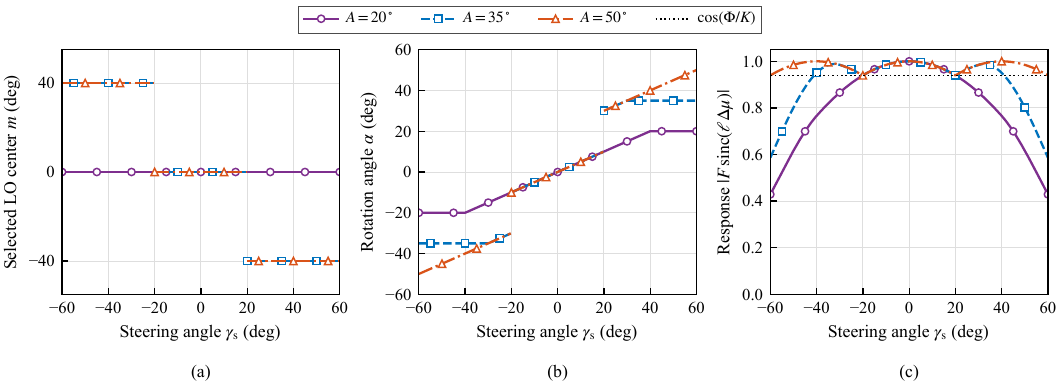}
  \caption{Beam control \eqref{eq:tolerant-response} for $\{-40,0,40\}\degree$
  ($\ell=\RTEll$) at three rotation ranges: (a) selected LO coverage center,
  (b) rotation angle, and (c) response $\abs{F\sinc(\ell\Delta\mu)}$ with
  upper bound $\cos(\Phi/K)$ dotted.}
  \label{fig:control}
\end{figure*}

Fig.~\ref{fig:control} shows the LO and rotation angle selected by
Algorithm~\ref{alg:control} for Layout~III ($\{-40,0,40\}\degree$). At $A=\BCRangeFull\degree=A_3$, each
LO matches its best-polarized third of the sector, with worst response
$\BCWorstFull$. By the mirror rule of Corollary~\ref{cor:mirror}, this third
lies on the opposite side of boresight, so the LO at $40\degree$ serves
$\gs<-20\degree$ in Fig.~\ref{fig:control}(a). Reducing $A$ to $\BCRangeMid\degree$ saturates rotation near
the sector edges, where the receiver accepts phase mismatch to retain a better
polarization factor (worst response \BCWorstMid). At
$A=\BCRangeLow\degree$ only the rear-normal LO is used (worst response
\BCWorstLow), because the outer LOs can then be matched only on their poorly
polarized side. Table~\ref{tab:layouts} summarizes Layouts~I--III, whose worst
$\abs F$ under exact matching lies on the floor \eqref{eq:floor}. In Layout~I, the endfire LOs match the sector edges
near the flat orientation at a lower polarization factor.

\subsection{Scanning rate}
\label{subsec:rates}

\begin{figure*}[t]
  \centering
  \includegraphics[width=\textwidth]{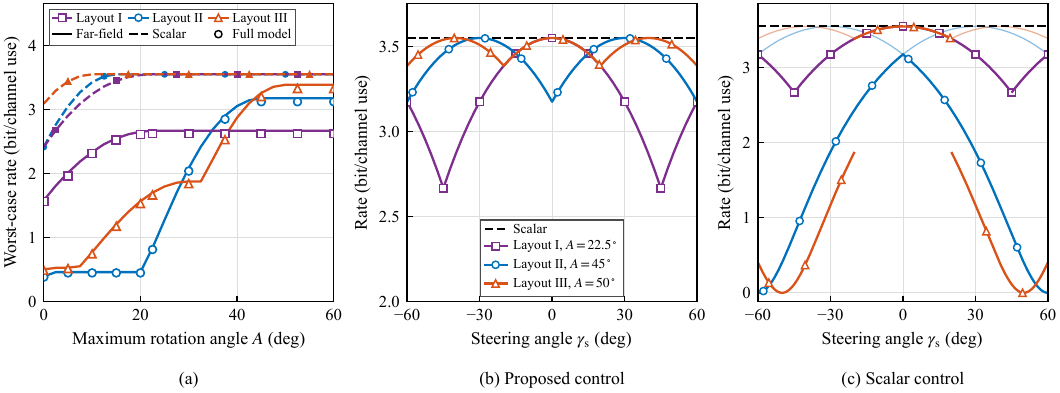}
  \caption{Scanning rate (bit per complex channel use) of Layouts~I--III
  (Table~\ref{tab:layouts}) at $\ell=\RTEll$. (a) Worst rate
  \eqref{eq:objective} versus $A$: far-field white noise (solid), exact
  channel with full covariance (markers), and scalar model (dashed).
  (b) Settled rate across the sector under Algorithm~\ref{alg:control} (axis
  from 2~bit), and (c) under scalar control with thin curves reproducing (b),
  both in the dyadic model; dashed lines show the scalar model.}
  \label{fig:overview-rate}
\end{figure*}

\begin{table}[t]
  \centering
  \caption{Layouts~I--III. Geometric rows: exact matching. Rate rows: settled
  design, $\ell=\RTEll$, bit per complex channel use.}
  \label{tab:layouts}
  \setlength{\tabcolsep}{2.8pt}
  \begin{tabular}{@{}lccc@{}}
    \toprule
    Layout & I & II & III\\
    $m$ (deg) & $\{-90,0,90\}$ & $\{-30,30\}$ & $\{-40,0,40\}$\\
    \midrule
    worst $\abs F$, exact matching & \PLFacThree & \PLFacTwo & \PLFacInner\\
    smallest $A$ attaining it (deg) & \PLTravelThree & \PLTravelTwo & \PLTravelInner\\
    worst direction & handover & $0$, edge & handover, edge\\
    \midrule
    settles at $A$ (deg) & \RTSetThreeA & \RTSetTwoA & \RTSetInnerA\\
    worst rate, far field & \RTSetThreeRate & \RTSetTwoRate & \RTSetInnerRate\\
    worst rate, full model & \RTSetThreeFull & \RTSetTwoFull & \RTSetInnerFull\\
    scalar ctrl., dyadic / full & \RTSetThreeScTrue\,/\,\RTSetThreeScFull & \RTSetTwoScTrue\,/\,\RTSetTwoScFull & \RTSetInnerScTrue\,/\,\RTSetInnerScFull\\
    worst rate, scalar model & \RTSetThreeScalar & \RTSetTwoScalar & \RTSetInnerScalar\\
    largest unwanted lobe (dB) & $\RTSetThreeLobe$ & $\RTSetTwoLobe$ & $\RTSetInnerLobe$\\
    \bottomrule
  \end{tabular}
\end{table}

Fig.~\ref{fig:overview-rate}(a) plots the worst rate against $A$. Its markers
evaluate \eqref{eq:exact-channel} and $\mathrm{SNR}_{\mathrm{full}}$ using the far-field control of Algorithm~\ref{alg:control} (without re-optimization) over \RTCoarseDirs{} directions plus the worst direction, at \RTFraunhoferMult{} times the Fraunhofer distance. At this distance, far-field and exact rates agree within $\RTMaxGapPct\%$, BBR, electronics and projection noise remain below $\RTMaxEtaPct\%$, $\RTMaxItnPct\%$ and $\RTMaxQpnPct\%$ of shot noise, respectively, and $\vect w\propto\vect h$ stays within $\RTMaxMrcGap\times10^{-6}$~bit of $\vect w\propto\vect R_{\mathrm w}^{-1}\vect h$. By
Corollary~\ref{cor:endfire}, the endfire pair gives zero rate for all $A$,
and the single rear-normal LO settles at $A=\RTSetOneA\degree$ with
\RTSetOneRate{} bit. Each of Layouts~I--III settles at
its corresponding smallest $A$ in Table~\ref{tab:layouts}, where every direction is
matched by its best-polarized LO. Coverage alone is not sufficient.
Layout~II covers the sector at $A=\Phi/(2K)=\RTCoverA\degree$ but reaches only
\RTCoverRate{} bit there, because the null of its LO at $30\degree$ falls on
the sector edge, as noted in Remark~2. For a settled design, \eqref{eq:snr} gives the closed-form rate
\begin{equation}
  R_{\min}=\log_2\Bigl(1+N\,\mathrm{SNR}_1\min_{\gs}\abs F^2\Bigr),
  \label{eq:plateau}
\end{equation}
with $N\,\mathrm{SNR}_1=\RTArraySnr$ ($\RTArraySnrDb$~dB), yielding the settled rates in
Table~\ref{tab:layouts}. By
Proposition~\ref{prop:plateau}, Layouts~II and~III achieve the highest worst
rates possible with two and three LOs, respectively. Layout~I, which needs the
least rotation, performs best at small $A$ until Layout~II surpasses it
at $A=\RTCrossTwo\degree$, and Layout~III leads from $A=\RTCrossInner\degree$
onward.

Fig.~\ref{fig:overview-rate}(b) shows the settled rate profiles across the sector, with minima at
the worst directions in Table~\ref{tab:layouts}. Under the perturbations
$\mathcal P$ of Table~\ref{tab:sim-params}, applied with nominal control, settled designs lose at most
\RTPerturbSettled{} bit.

Under the scalar model (dashed), Layouts~I--III reach $\RTScalarTop$~bit by $A=\RTScalarSettleHi\degree$, as does the blind endfire pair at $A=45\degree$, overstating the settled rates by \RTScalarOverLo{}--\RTScalarOverHi{}~bit and settling Layouts~II and~III at $A=\RTScalarSetTwoA\degree$ and $\RTScalarSetInnerA\degree$, where the dyadic rates are \RTScalarStopTwoRate{} and \RTScalarStopInnerRate{}~bit. In Fig.~\ref{fig:overview-rate}(c), scalar control matches Algorithm~\ref{alg:control} for Layout~I, whose LOs never tie, whereas for Layouts~II and~III it scores mirror-image LOs equally and picks the nearest one, whose polarization peak $-m$ lies on the opposite side of boresight. Consequently, rates drop to zero at $\gs=\pm\RTScNullTwo\degree$ and $\pm\RTScNullInner\degree$, and fall below 1~bit over \RTSetTwoScBelowOne\% and \RTSetInnerScBelowOne\% of the sector. Depending on tie-breaking, the scalar worst rate ranges from zero to the $\RTSetTwoRate$ and $\RTSetInnerRate$~bit of Algorithm~\ref{alg:control}, with a worst expected rate of $\RTSetTwoScExp$ and $\RTSetInnerScExp$~bit under random tie-breaking.

\subsection{Array pattern}
\label{subsec:pattern-results}

\begin{figure*}[t]
  \centering
  \includegraphics[width=\textwidth]{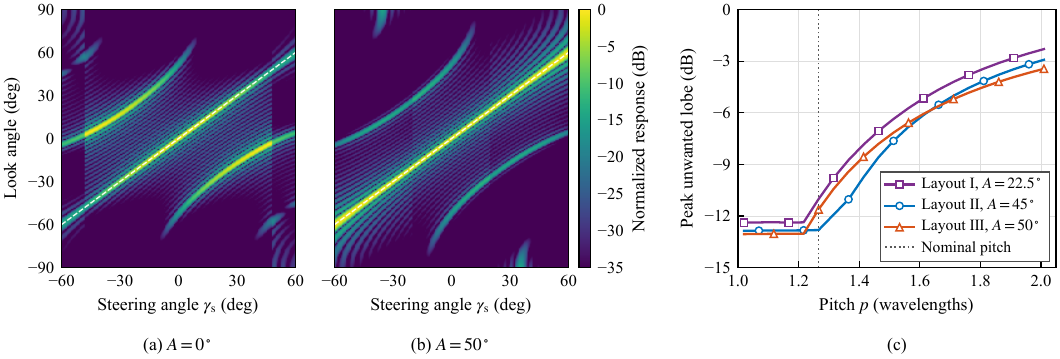}
  \caption{Array pattern \eqref{eq:pattern} (dB, $\ell=\RTEll$, in-plane
  polarization). (a), (b) Response of $\{-40,0,40\}\degree$ for fixed cells
  ($A=0\degree$) and at the settled $A$, scaled by
  $\abs{F(\gs)\sinc[\ell\Delta\mu(\gs)]}^2$ so $0$~dB is the matched,
  $\abs F=1$ reference (white dashed: $\gamma=\gs$). (c) Peak unwanted lobe
  over the sector versus pitch for settled Layouts~I--III (vertical dotted:
  nominal array of Table~\ref{tab:sim-params}).}
  \label{fig:pattern}
\end{figure*}

Since $p>\lambda$, grating lobes are visible. Figs.~\ref{fig:pattern}(a)
and (b) compare fixed and
rotated cells for Layout~III, with the direction $\gamma$ of a second source on
the vertical axis. The main beam runs along the diagonal, off-diagonal ridges
are grating lobes, and the seams in Fig.~\ref{fig:pattern}(a) mark LO
switching. At $\gs=\ARDwellSteer\degree$, a grating
lobe lies at $\ARDwellGrating\degree$. With fixed cells ($A=0\degree$), the
array factor steers to $\ARDwellSteer\degree$ while the cell's phase-matching
peak stays near boresight, so the main beam drops to
$\ARDwellFixedBeam$~dB and the grating lobe exceeds
the served response by $\ARDwellFixedLobe$~dB. At the settled range
$A=\ARDwellRange\degree$, matched rotation aligns the element peak with
$\ARDwellSteer\degree$, so the main beam stays within $\ARDwellRotBeamLoss$~dB
of full strength and the strongest unwanted lobe drops to
$\ARDwellRotLobe$~dB relative to the main beam, near the first array-factor sidelobe. Across the sector, the settled
designs of Table~\ref{tab:layouts} keep unwanted lobes at or below
$\RTSetLobeMax$~dB, whereas at $A=0\degree$ grating lobes exceed the served
response by \RTLobeZeroLo{}--\RTLobeZeroHi~dB.

Fig.~\ref{fig:pattern}(c) varies $e$ from $0$ to $\ARExtraHi$, i.e., $p$ from
$\ARPitchLo\lambda$ to $\ARPitchHi\lambda$. The peak unwanted lobe stays near its $e=0$
level up to a knee at $e=\ARKneeExtra$ ($p=\ARKneePitch\lambda$), where grating lobes
still fall on a weak element response, and rises to between $\ARWideLobeLo$ and
$\ARWideLobeHi$~dB at $e=\ARExtraHi$. The nominal $e=\RTExtra$ lies just
past this knee, at most \ARSetRiseHi~dB above the $e=0$ level.

\section{Conclusion}
\label{sec:conclusion}

In this paper, we have analyzed polarization effects in a jointly rotatable
RAQR array with fixed rear LOs using the dyadic Green's function, and derived
polarization bounds, a beam control scheme and a design procedure. Since cell
rotation adjusts only the axial phase matching and leaves the LO readout axis
unchanged, the rotation range and the number of LOs limit the worst-case
polarization separately and cannot substitute for each other. It is shown that
the scalar model overestimates the achievable rate and cannot distinguish
mirror-image LOs, which can cause signal nulls at some steering angles. A
rear-normal LO with endfire LOs suits a small rotation range, and the
equipartition layout gives the best worst-case rate for its number of LOs once
the range is wide enough. On a finite rail, a cell length near unit optical
depth nearly maximizes the array SNR at a fixed per-cell optical input, and
matched rotation suppresses the visible grating lobes. Close agreement with
the exact dyadic channel and the full noise covariance confirms that a
far-field, white-noise analysis of one cell suffices for design.

\appendices

\section{Finite-Length Integration}
\label{app:finite-length}

This appendix derives the local plane wave \eqref{eq:cell-local-plane-wave}
and the cell integral \eqref{eq:sinc-gate} from the kernel
\eqref{eq:projected-kernel}. Under the $e^{+\jj\omega t}$ convention the
free-space dyadic Green's function is
\begin{equation}
  \begin{aligned}
  &\Gdyad(\vect r,\vect r_{\mathrm s};k_{\mathrm s})
    =\frac{e^{-\jj k_{\mathrm s}\mathcal R}}{4\pi\mathcal R}\\
  &\quad\times\Bigl[
    \Bigl(1-\frac{\jj}{k_{\mathrm s}\mathcal R}
             -\frac{1}{(k_{\mathrm s}\mathcal R)^2}\Bigr)\Iden\\
  &\qquad-\Bigl(1-\frac{3\jj}{k_{\mathrm s}\mathcal R}
             -\frac{3}{(k_{\mathrm s}\mathcal R)^2}\Bigr)
    \uvec e\,\uvec e^{\trans}\Bigr],
  \end{aligned}
  \label{eq:full-dyad}
\end{equation}
with $\mathcal R\triangleq\norm{\vect r-\vect r_{\mathrm s}}$ and
$\uvec e\triangleq(\vect r-\vect r_{\mathrm s})/\mathcal R$. Its envelope, its
vector structure and its phase all depend on the field point.

First, at a point $\vect r=\vect r_n(s)$ of the
sampled region, $\norm{\vect r_n(s)}\le D/2$. With $D/R\ll1$,
$1/\mathcal R\simeq1/R$ and $\uvec e\simeq\ks$ in the prefactor and in the
bracket of \eqref{eq:full-dyad}, so that the kernel
\eqref{eq:projected-kernel} becomes
\begin{equation}
  a_n(s)\simeq\vect p_{\mathrm l}^{\herm}
  \Gdyad(\vect 0,\vect r_{\mathrm s};k_{\mathrm s})\vect p_{\mathrm s}\,
  e^{-\jj k_{\mathrm s}[\mathcal R_n(s)-R]} .
  \label{eq:frozen-kernel}
\end{equation}
Here $\Gdyad(\vect 0,\vect r_{\mathrm s};k_{\mathrm s})$ is the exact dyad at
the array center. It still contains the terms in $1/(k_{\mathrm s}R)$ and
$1/(k_{\mathrm s}R)^2$, meaning that no radiating-field approximation has been made.

Second, expanding
$\mathcal R_n(s)=\lVert R\,\ks+\vect r_n(s)\rVert$ to second order in $D/R$
gives
\begin{equation}
  \mathcal R_n(s)\simeq R+\ks\cdot\vect r_n(s)
  +\frac{\norm{\vect r_n(s)}^2-[\ks\cdot\vect r_n(s)]^2}{2R} .
  \label{eq:distance-expansion}
\end{equation}
Its last term is at most
$(D/2)^2/(2R)=D^2/(8R)$, which is the origin of the factor
$1/8$~\cite{bjornson2021primer}. Dropping it,
\begin{equation}
  e^{-\jj k_{\mathrm s}[\mathcal R_n(s)-R]}
  \simeq e^{-\jj k_{\mathrm s}\ks\cdot\vect r_n}\,
  e^{-\jj k_{\mathrm s}\mu_{\mathrm s}s} .
  \label{eq:separated-phase}
\end{equation}
At $s=0$, \eqref{eq:frozen-kernel} and \eqref{eq:separated-phase} give the
kernel at the cell center,
\begin{equation}
  a_n(0)\simeq\vect p_{\mathrm l}^{\herm}
  \Gdyad(\vect 0,\vect r_{\mathrm s};k_{\mathrm s})\vect p_{\mathrm s}\,
  e^{-\jj k_{\mathrm s}\ks\cdot\vect r_n},
  \label{eq:centre-kernel-exact}
\end{equation}
and substituting it back in \eqref{eq:frozen-kernel} gives
\eqref{eq:cell-local-plane-wave}.

Third, before the wavenumbers are set equal,
\eqref{eq:cell-local-plane-wave} gives the cell integral
\begin{equation}
  \int_{-L/2}^{L/2}a_n(s)\,e^{+\jj k_{\mathrm l}\mu_{\mathrm l}s}\dd s
  \simeq a_n(0)\,L\sinc\Bigl[
  \frac{L(k_{\mathrm s}\mu_{\mathrm s}-k_{\mathrm l}\mu_{\mathrm l})}{2\pi}\Bigr],
  \label{eq:unequal-wavenumbers}
\end{equation}
which reduces to \eqref{eq:sinc-gate} for
$k_{\mathrm s}\approx k_{\mathrm l}=k$.

\section{Cell-Center Field and Polarization Factor}
\label{app:cell-centre}

This appendix derives the cell-center kernel \eqref{eq:cell-centre-kernel}
and the polarization factor \eqref{eq:polarization-factor}. By
\eqref{eq:centre-kernel-exact}, the kernel at the cell center contains
\eqref{eq:full-dyad} evaluated at the array center, where $\mathcal R=R$ and
$\uvec e=\ks$. With $k_{\mathrm s}R\gg1$, the terms in
$1/(k_{\mathrm s}R)$ and $1/(k_{\mathrm s}R)^2$ are dropped; after the factor
$1/R$ these are the $1/R^2$ and $1/R^3$ contributions. The dyad reduces to
\begin{equation}
  \Gdyad(\vect 0,\vect r_{\mathrm s};k_{\mathrm s})\simeq
  \frac{e^{-\jj k_{\mathrm s}R}}{4\pi R}
  \bigl(\Iden-\ks\ks^{\trans}\bigr),
  \label{eq:radiating-dyad}
\end{equation}
the transverse radiating structure of~\cite{dardari2020surfaces}. Substituted
in \eqref{eq:centre-kernel-exact}, it yields the cell-center kernel in the
plane-wave form of~\cite{mishchenko2018sources} under the $e^{+\jj\omega t}$
convention,
\begin{equation}
  a_n(0)\simeq\frac{e^{-\jj k_{\mathrm s}R}}{4\pi R}\,
  e^{-\jj k_{\mathrm s}\ks\cdot\vect r_n}\,F .
  \label{eq:cell-centre-kernel}
\end{equation}

For the source \eqref{eq:source-polarization} and
the LO \eqref{eq:lo-polarization}, the factor $F$ in \eqref{eq:cell-centre-kernel} becomes
\begin{equation}
  \begin{aligned}
  F&=\vect p_{\mathrm l}^{\herm}\vect p_{\mathrm s}
      -(\vect p_{\mathrm l}^{\herm}\ks)(\ks^{\trans}\vect p_{\mathrm s})\\
   &=\vect p_{\mathrm l}^{\herm}\vect p_{\mathrm s}\\
   &=\cos\psi\;\vect a(\gl+90\degree)^{\trans}\vect a(\gs+90\degree)\\
   &=\cos\psi\,\cos(\gl-\gs),
  \end{aligned}
  \label{eq:polarization-factor-steps}
\end{equation}
where the second line uses the transversality
$\ks^{\trans}\vect p_{\mathrm s}=0$ of \eqref{eq:source-polarization} and the
third $\vect p_{\mathrm l}^{\herm}\uvec y=0$.

\section{Proof of Proposition~\ref{prop:floor}}
\label{app:floor}

Put $\xi\triangleq\gs-\alpha$, so that the matched factor is
$\abs{\cos 2\xi}$. The LO that is matched at the rotation angle $\alpha$ has
$m=2\xi-\gs$ by \eqref{eq:mismatch-factored}. The two constraints of
\eqref{eq:free-lo-factor} therefore confine $\xi$ to one interval,
\begin{equation}
  \max\Bigl\{\gs-A,\,\tfrac{\gs-90\degree}{2}\Bigr\}\le\xi\le
  \min\Bigl\{\gs+A,\,\tfrac{\gs+90\degree}{2}\Bigr\},
  \label{eq:delta-interval}
\end{equation}
in which the first entry of each pair is the rotation range and the second the rear-LO
constraint. The function $\abs{\cos2\xi}$ has its only local maxima at
multiples of $90\degree$. Its maximum over an interval is therefore one if
the interval contains a multiple of $90\degree$, and is otherwise attained at
an endpoint.

Take $\gs\ge0$; the sector is symmetric. If $\gs\le A$ the interval contains
$\xi=0$ and $F^{\star}=1$. Otherwise both endpoints lie in
$(0\degree,90\degree)$ and $F^{\star}=\max\{E_1,E_2\}$, with
\begin{align}
  E_1(\gs)&=\abs{\cos 2(\gs-A)},
  \label{eq:lower-endpoint}\\
  E_2(\gs)&=
  \begin{cases}
    \abs{\cos 2(\gs+A)}, & \gs\le90\degree-2A,\\
    \sin\gs, & \gs\ge90\degree-2A,
  \end{cases}
  \label{eq:upper-endpoint}
\end{align}
the values at the lower and the upper endpoint of \eqref{eq:delta-interval};
the second line of \eqref{eq:upper-endpoint} is the rear-LO constraint. $E_1$
falls from one at $\gs=A$ to zero at $\gs=A+45\degree$. $E_2$ is zero at
$\gs=45\degree-A$ and rises from there. The worst direction is where the two
cross.

If $A\le22.5\degree$, then at $\gs=45\degree$,
$E_1=\cos(90\degree-2A)=\sin2A$ and
$E_2=\abs{\cos(90\degree+2A)}=\sin2A$. Below $45\degree$ the larger is $E_1$,
above it $E_2$, and once the rear-LO constraint binds,
$\sin\gs\ge\cos2A\ge\sin2A$. The minimum is $\sin2A$.

If $22.5\degree\le A\le A_{\mathrm b}$, the crossing lies
in the rear-LO case: $\cos2(\gs-A)=\sin\gs$ gives
$\gs^{\star}=30\degree+2A/3$, which satisfies $\gs^{\star}\ge90\degree-2A$
exactly when $A\ge22.5\degree$ and $\gs^{\star}\le\Phi$ exactly when
$A\le\tfrac32(\Phi-30\degree)$. $E_1$ is the larger below $\gs^{\star}$ and
$E_2$ above, so the minimum is $\sin\gs^{\star}$.

If $A_{\mathrm b}\le A\le\Phi$, the crossing lies outside
the sector, $E_1$ governs throughout and is least at the edge:
$\cos2(\Phi-A)$.

If $A\ge\Phi$, every steering angle of the sector has $\gs\le A$, and
$F^{\star}=1$. \hfill$\blacksquare$

\section{Proof of Proposition~\ref{prop:plateau}}
\label{app:plateau}

Let $\rho(x)\triangleq\min_{n\in\mathbb Z}\abs{x-180\degree n}$ be the distance
from $x$ to the nearest multiple of $180\degree$, so that
$\abs{\cos x}=\cos \rho(x)$ and $0\le \rho(x)\le90\degree$.

Consider first a single LO. Let $c\in[0,1]$ and $\tau\triangleq\arccos c$. LO $m$ gives a
factor of at least $c$ on the set
\begin{equation}
  S_m\triangleq\bigl\{\gs\in[-\Phi,\Phi]:\ \rho(\gs+m)\le\tau\bigr\},
  \label{eq:covered-set}
\end{equation}
which is the sector intersected with the intervals of length $2\tau$ centered
on $-m+180\degree n$. A window of length $180\degree$ meets these intervals in
a total length $2\tau$, and the sector is a window of length
$2\Phi\le180\degree$. The length of $S_m$ is therefore at most $2\tau$.

To establish the upper bound, let $P_{\min}(\mathcal M,A)\ge c$. Then every steering angle of
the sector lies in $S_m$ for some $m\in\mathcal M$, so that
$2\Phi\le2K\tau$, that is, $c\le\cos(\Phi/K)$. This is
\eqref{eq:plateau-bound}. The argument uses the polarization factor alone:
since $\abs{F\sinc(\ell\Delta\mu)}\le\abs F$, it holds unchanged when a phase
mismatch is tolerated, at every cell length.

To show that the bound is attained, note that for the equipartition layout the set of mirror images
$\{-m_j\}$ is the layout itself, and the intervals
$\abs{\gs+m_j}\le\Phi/K$ tile the sector. Let each steering angle be served
by the LO of its interval. Its factor is $\cos(\gs+m_j)\ge\cos(\Phi/K)$. By
\eqref{eq:mismatch-factored} its matched rotation angle is
$\alpha^{\star}=(\gs-m_j)/2=-m_j+(\gs+m_j)/2$, and
$\abs{m_j}\le\Phi-\Phi/K$, so that
\begin{equation}
  \abs{\alpha^{\star}}\le\Phi-\frac{\Phi}{K}+\frac{\Phi}{2K}=A_K .
  \label{eq:plateau-rotation}
\end{equation}
With the bound, $P_{\min}=\cos(\Phi/K)$ for every $A\ge A_K$.

The rotation range $A_K$ is also necessary. At the sector edge, $\gs=\Phi$,
$\Phi+m_j=(2j-1)\Phi/K$. For $j=1$ this is $\Phi/K$. For $j\ge2$ it is at
least $3\Phi/K$ and at most $2\Phi-\Phi/K<180\degree-\Phi/K$, so that
$\rho(\Phi+m_j)>\Phi/K$. Only the LO $m_1=-\Phi+\Phi/K$ gives the edge the factor
$\cos(\Phi/K)$, and its matched rotation angle there is
$\Phi-\Phi/(2K)=A_K$.

It remains to show uniqueness. Equality in the bound requires every $S_m$ to have the
length $2\Phi/K$ and no two of them to overlap in more than a point. Two
neighboring intervals are $180\degree-2\tau$ apart and the sector is shorter
than $180\degree$, so that a set $S_m$ with pieces of two intervals has one
piece at each end of the sector and the length
$2\Phi+2\tau-180\degree<2\tau$. Every $S_m$ is therefore one whole interval
of length $2\Phi/K$ inside the sector, and $K$ such intervals cover a sector
of length $2\Phi$ only by tiling it, with their centers $-m_j$ at the
equipartition points.

Finally, $A_K\ge A_{\mathrm b}$ is equivalent to $\Phi(1+1/K)\le90\degree$, and
the third case of \eqref{eq:floor} then gives
$F_{\min}(A_K)=\cos2(\Phi-A_K)=\cos(\Phi/K)$. \hfill$\blacksquare$

\bibliographystyle{IEEEtran}
\bibliography{article}

\end{document}

%% file: fig2_numbers.tex
\newcommand{\RTOptDepth}{1.01}
\newcommand{\RTEllCellBest}{1.83}

\newcommand{\RTEllCountGain}{0.3}
\newcommand{\RTEllLong}{2}
\newcommand{\RTEllLongCells}{9}

\newcommand{\RTEllLongLoss}{1.1}
\newcommand{\RTEllTotBest}{1.97}

\newcommand{\RTTotGain}{1.5}
\newcommand{\RTCoupleTotalW}{14.5}

\newcommand{\CLRange}{50}

\newcommand{\CLOffsetMax}{6}

\newcommand{\CLRateOne}{3.39}

\newcommand{\CLRateMaxOne}{3.20}

\newcommand{\CLRateFour}{1.22}

\newcommand{\CLRateMaxFour}{0.07}
\newcommand{\CLTotRateTwo}{3.85}

\newcommand{\CLTotCross}{5.4}

%% file: fig3_numbers.tex
\newcommand{\PLSector}{60}

\newcommand{\PLDenseZeroOne}{0.482}
\newcommand{\PLDenseScalarMin}{0.999}

\newcommand{\PLLongEll}{4}

\newcommand{\PLLongExcessMax}{0.11}

%% file: fig4_numbers.tex
\newcommand{\BCRangeLow}{20}
\newcommand{\BCRangeMid}{35}
\newcommand{\BCRangeFull}{50}
\newcommand{\BCWorstLow}{0.43}
\newcommand{\BCWorstMid}{0.59}
\newcommand{\BCWorstFull}{0.940}

\newcommand{\PLMapSteer}{40}
\newcommand{\PLMapTravel}{15}
\newcommand{\PLMapScalar}{1.00}
\newcommand{\PLMapVector}{0.74}
\newcommand{\PLMapM}{-3.5}

\newcommand{\PLMapMatched}{21.75}

%% file: fig6_numbers.tex
\newcommand{\RTEll}{1}
\newcommand{\RTWidth}{0.2}
\newcommand{\RTExtra}{0.25}
\newcommand{\RTPitch}{1.266}
\newcommand{\RTCells}{16}
\newcommand{\RTRail}{20}
\newcommand{\RTTravelStep}{2.5}

\newcommand{\RTLoadMOhm}{1}
\newcommand{\RTElecTemp}{290}
\newcommand{\RTExtraMm}{10.8}

\newcommand{\RTSignalField}{154.9}
\newcommand{\RTLoField}{115.2}
\newcommand{\RTLoRabi}{2.1}
\newcommand{\RTBandwidth}{100}
\newcommand{\RTProbePower}{7}
\newcommand{\RTCouplePower}{908}
\newcommand{\RTBeamWaist}{3.01}
\newcommand{\RTCellTemp}{10}
\newcommand{\RTEnvTemp}{290}
\newcommand{\RTEtaPd}{0.8}
\newcommand{\RTLambdaProbeNm}{852}
\newcommand{\RTLambdaCoupleNm}{510}

\newcommand{\RTLambdaCm}{4.32}
\newcommand{\RTMuAu}{1443}
\newcommand{\RTMuOneTwoAu}{2.586}
\newcommand{\RTMuTwoThreeAu}{0.0187}
\newcommand{\RTOmegaProbe}{0.64}
\newcommand{\RTOmegaCouple}{1.66}
\newcommand{\RTDensityExp}{5.65}

\newcommand{\RTChiVal}{23.48}
\newcommand{\RTChiDot}{2.30}
\newcommand{\RTRydbergAtomsM}{5.48}
\newcommand{\RTCoherenceUs}{0.77}
\newcommand{\RTGammaTwo}{5.22}
\newcommand{\RTGammaThree}{3.99}
\newcommand{\RTGammaFour}{1.75}
\newcommand{\RTLaserLw}{100}
\newcommand{\RTTransit}{9.95}
\newcommand{\RTFraunhoferMult}{40}
\newcommand{\RTCoarseDirs}{25}
\newcommand{\RTMaxGapPct}{4.3}
\newcommand{\RTMaxEtaPct}{4.7}
\newcommand{\RTMaxItnPct}{3.6}
\newcommand{\RTMaxQpnPct}{0.01}
\newcommand{\RTMaxMrcGap}{1.7}

\newcommand{\RTArraySnr}{10.7}
\newcommand{\RTArraySnrDb}{10.3}
\newcommand{\RTScalarTop}{3.55}

\newcommand{\RTCrossTwo}{35}
\newcommand{\RTCrossInner}{45}
\newcommand{\RTScalarSettleHi}{22.5}
\newcommand{\RTScalarOverLo}{0.16}
\newcommand{\RTScalarOverHi}{0.88}

\newcommand{\RTPerturbSettled}{0.01}

\newcommand{\RTSetLobeMax}{-11.0}
\newcommand{\RTLobeZeroLo}{6.5}
\newcommand{\RTLobeZeroHi}{13.3}
\newcommand{\RTCoverA}{15}
\newcommand{\RTCoverRate}{0.46}
\newcommand{\PLFacTwo}{0.866}
\newcommand{\PLTravelTwo}{45}
\newcommand{\PLFacThree}{0.707}
\newcommand{\PLTravelThree}{22.5}
\newcommand{\PLFacInner}{0.940}
\newcommand{\PLTravelInner}{50}
\newcommand{\RTSetOneA}{30}
\newcommand{\RTSetOneRate}{1.88}
\newcommand{\RTSetTwoA}{45}
\newcommand{\RTSetTwoRate}{3.17}
\newcommand{\RTSetThreeA}{22.5}
\newcommand{\RTSetThreeRate}{2.67}
\newcommand{\RTSetInnerA}{50}
\newcommand{\RTSetInnerRate}{3.39}
\newcommand{\RTSetTwoFull}{3.12}
\newcommand{\RTSetTwoScalar}{3.55}
\newcommand{\RTSetTwoScTrue}{0.00}
\newcommand{\RTSetTwoScFull}{0.00}
\newcommand{\RTSetTwoScExp}{1.59}
\newcommand{\RTSetTwoScBelowOne}{30}

\newcommand{\RTScalarSetTwoA}{15}
\newcommand{\RTScalarStopTwoRate}{0.46}
\newcommand{\RTSetTwoLobe}{-12.8}
\newcommand{\RTSetThreeFull}{2.62}
\newcommand{\RTSetThreeScalar}{3.55}
\newcommand{\RTSetThreeScTrue}{2.67}
\newcommand{\RTSetThreeScFull}{2.62}

\newcommand{\RTSetThreeLobe}{-11.0}
\newcommand{\RTSetInnerFull}{3.33}
\newcommand{\RTSetInnerScalar}{3.55}
\newcommand{\RTSetInnerScTrue}{0.00}
\newcommand{\RTSetInnerScFull}{0.00}
\newcommand{\RTSetInnerScExp}{1.89}
\newcommand{\RTSetInnerScBelowOne}{47}

\newcommand{\RTScalarSetInnerA}{10}
\newcommand{\RTScalarStopInnerRate}{0.77}
\newcommand{\RTSetInnerLobe}{-11.6}
\newcommand{\RTScNullTwo}{60}
\newcommand{\RTScNullInner}{50}

%% file: fig7_numbers.tex
\newcommand{\ARDwellSteer}{45}
\newcommand{\ARDwellRange}{50}
\newcommand{\ARDwellGrating}{-4.8}
\newcommand{\ARDwellFixedBeam}{-11.9}

\newcommand{\ARDwellFixedLobe}{11.8}
\newcommand{\ARDwellRotBeamLoss}{0.03}
\newcommand{\ARDwellRotLobe}{-13.2}

\newcommand{\ARExtraHi}{1}
\newcommand{\ARPitchLo}{1.02}
\newcommand{\ARPitchHi}{2.01}

\newcommand{\ARKneeExtra}{0.2}
\newcommand{\ARKneePitch}{1.22}
\newcommand{\ARSetRiseHi}{1.4}

\newcommand{\ARWideLobeLo}{-3.4}
\newcommand{\ARWideLobeHi}{-2.3}